\pdfoutput=1
\documentclass[aps,pra,reprint,amsmath,amssymb,superscriptaddress,floatfix]{revtex4-2}
\usepackage{bm}
\usepackage{graphicx}
\usepackage{booktabs}
\newcommand{\Ez}{E_0}
\newcommand{\rrms}{r_{\mathrm{rms}}}
\newcommand{\bR}{\bm{R}}
\newcommand{\br}{\bm{r}}
\newcommand{\bS}{\bm{t}}
\newcommand{\bse}{\bm{s}}
\newcommand{\bee}{\bm{e}}
\begin{document}

\title{Unified formulation of Gaussian expansion methods and a five-body benchmark with the parallel stochastic variational method}

\author{Shigeyoshi Aoyama}
\email{shigeyoshi.aoyama@kek.jp}
\affiliation{Computing Research Center, High Energy Accelerator Research Organization (KEK), Tsukuba, Ibaraki 305-0801, Japan}

\begin{abstract}
In precise calculations of few-body systems with Gaussian basis functions, the Correlated Gaussian (CG) and the Infinitesimally-Shifted Gaussian Lobe (ISGL) are widely used. The two have developed independently as separate computational methods that should give the same answer. In this paper, we unify the two in a single formulation and show their equivalence for five-body systems, both analytically and numerically. When the relation known for four-body systems between the CG basis functions with the Global Vector Representation (GVR) and the basis functions written in partial waves for each Jacobi coordinate is extended to five-body systems, the ISGL basis function is the CG+GVR basis function in which the matrix in the exponent is diagonal on the Jacobi coordinates and the global vectors are the Jacobi coordinates themselves. The matrix elements of the two are obtained from the overlap of the same generating function, and the only difference is the projection onto the angular momentum: a limiting operation in the ISGL and a Taylor Expansion Projection (TEP) in the GVR. The two are therefore equivalent not only for converged solutions but also for each individual basis function. In calculations of the ground state of five $^4$He atoms interacting through a Gaussian two-body force, we compare a calculation based on the original five-body ISGL code with the CG+QGVR calculation, which extends the four-body CG+TGVR formulation to five-body systems. The matrix elements agree with differences of $3\times10^{-13}$ or less, and in quadruple precision the Stochastic Variational Method (SVM) selects the same basis functions and gives the same energy. For the ground-state energy, we obtain $-1.30874$~K in the CG+SGVR calculation with the Parallel SVM$^{+}$, a two-stage use of the Parallel SVM, which is an extension of the SVM. The conventional ISGL calculation with range parameters in geometric progression gives $-1.30846$~K, and the ISGL calculation with the SVM gives $-1.30869$~K with one twelfth of the basis functions.
\end{abstract}

\maketitle

\section{Introduction}
\label{sec:intro}

Machine learning and generative AI have developed rapidly in recent years. Quantum computers are attracting attention as a fundamental technology that will support them, and the competition to develop them is intense. Precise calculations of quantum-mechanical few-body problems are one of the important means of investigating the basic operating principles of quantum computers.

One of the representative approaches to solving few-body problems accurately is to use Gaussian-type functions as basis functions \cite{Kamimura1988,Hiyama2003,Varga1994,Suzuki1998,Mitroy2013}. Many such methods have been proposed and developed; among them, the Correlated Gaussian (CG) \cite{Suzuki1998,Mitroy2013} and the Infinitesimally-Shifted Gaussian Lobe (ISGL) \cite{Hiyama2003,Hiyama2012} are well known and widely applied. Both are flexible basis functions that are expected to be able to describe the wave function completely. Their converged solutions are therefore expected to agree. The two have nevertheless developed independently, in competition with each other, as separate computational methods that should give the same answer. As the number of particles that can be treated increases, more systems can be analyzed and systematic analyses become possible. Such calculations can also serve as a foundation for other model calculations that are valid when the number of particles is large. Calculations for systems of six or more particles have also been carried out \cite{Varga1995}, but the frontier of precise calculations in which the convergence of the energy is examined to high digits by increasing the number of basis functions is now moving from four-body to five-body systems.

In this paper, we unify the CG and the ISGL in a single formulation that starts from the same generating function, and show the mathematical equivalence of the two. This formulation, in which the matrix elements are obtained from the generating function by projection, does not depend on the number of particles. The ISGL and the GVR differ only in this projection: the ISGL uses a limiting operation, and the GVR uses a Taylor Expansion Projection (TEP). In this paper, among the three- to five-body systems that can currently be solved accurately, we take up the five-body system, the most difficult one, and give the expressions and the numerical results. In the CG+GVR framework, in which the Global Vector Representation (GVR) \cite{Varga1998,Suzuki2008,Aoyama2012} that has been used together with the CG is applied, the basis functions written in partial waves for each Jacobi coordinate have been expressed, for four-body systems, as basis functions of the Triple Global Vector Representation (TGVR), which uses three global vectors \cite{Aoyama2012}. Taking this as our starting point, we show analytically for five-body systems that the ISGL basis functions are expressed as basis functions of the Quadruple Global Vector Representation (QGVR), which uses four global vectors, and that the two are completely equivalent, not only for converged solutions but also for each individual basis function. Numerically, we compare a calculation based on the ISGL code written by Hiyama with the CG+QGVR calculation, which extends the TGVR formulation \cite{Aoyama2012} to five-body systems. This is a comparison between what has been built on each of the two sides that have developed independently. We show that the matrix elements of the two agree with differences of $3\times10^{-13}$ or less, and that the same eigenfunction is obtained whether the ISGL or the CG+QGVR is used. This unification makes the techniques developed on each side available to the other. An expression derived on one side can be rederived on the other side to check that the same expression is obtained, so that one can concentrate on coding without worrying about errors in the expressions. In addition, codes developed by independent groups can be compared to high digits, which greatly shortens the steps needed to verify the correctness of the results. These are of great help in practical situations in which the expressions and the codes become more complicated as the number of particles increases. We also take up the system of five $^4$He atoms as a typical five-body system and perform a precise calculation.

The calculations in this paper were made possible by the speedup provided by hybrid parallel computing that combines MPI and GPUs, which has developed in recent years. Since this does not change the content of the discussion in this paper, it will be described elsewhere. In Sec.~\ref{sec:method}, we describe the Hamiltonian and the basis functions, the unified formulation of the matrix elements of the CG+GVR and the ISGL, the Parallel SVM, which is an extension of the Stochastic Variational Method (SVM), and the Parallel SVM$^{+}$, in which the Parallel SVM is used in two stages, and the calculation of the ground-state energy by an iterative method without diagonalization. In Sec.~\ref{sec:results}, for the ground state of five $^4$He atoms, we present the energies obtained with the CG+SGVR, with the conventional ISGL, and with the ISGL combined with the SVM, and we verify the equivalence of the CG+QGVR and the ISGL. Finally, a summary and conclusions are given in Sec.~\ref{sec:summary}. The explicit expressions for the matrix elements are given in Appendix~\ref{sec:appendix}.

\section{Method}
\label{sec:method}

\subsection{Hamiltonian and basis functions}
\label{sec:hamiltonian}

We consider a system of five $^4$He atoms of mass $m$. The atoms are spin-0 bosons, and their internal structure is not considered. The total angular momentum of the ground state is 0. The Hamiltonian is
\begin{equation}
H = -\frac{\hbar^2}{2m}\sum_{i=1}^{5}\nabla_i^2 - T_{\mathrm{cm}} + \sum_{i<j}V(r_{ij})
\label{eq:H}
\end{equation}
where $T_{\mathrm{cm}}$ is the kinetic energy of the center of mass and $r_{ij} = |\br_i - \br_j|$ is the distance between atoms $i$ and $j$; we take $\hbar^2/m = 12.11928$~K\,\AA$^2$. For the interatomic force we use, for simplicity, the sum of two Gaussian functions,
\begin{equation}
V(r) = V_1\,e^{-\lambda_1 r^2} + V_2\,e^{-\lambda_2 r^2}
\label{eq:V}
\end{equation}
The first term is a short-range repulsion with $V_1 = 2000$~K and $\lambda_1 = 1$~\AA$^{-2}$, and the second term is an attraction with $V_2 = -8.2823$~K and $\lambda_2 = 0.082189$~\AA$^{-2}$ \cite{Naidon}. A realistic interatomic potential of $^4$He can also be treated with the same formulas for the matrix elements if it is approximated by a sum of Gaussian functions. Since its short-range repulsion is stronger than that of the present potential, however, more basis functions are expected to be needed for the energy to converge. Although the calculation becomes slower, numerical integration can also be used when necessary \cite{Hiyama2003,Suzuki1998}.

The wave function of a state with total angular momentum $J$ is expressed as a superposition of $N$ basis functions $\psi_a$,
\begin{equation}
\Psi = \sum_{a=1}^{N}C_a\,\psi_a
\label{eq:expansion}
\end{equation}
The coefficients $C_a$ and the energy $E$ are determined from the generalized eigenvalue problem
\begin{equation}
\begin{gathered}
\sum_{b=1}^{N}\bigl(\mathcal{H}_{ab} - E\,\mathcal{N}_{ab}\bigr)C_b = 0,\\
\mathcal{H}_{ab} = \langle\psi_a|H|\psi_b\rangle,\quad \mathcal{N}_{ab} = \langle\psi_a|\psi_b\rangle
\end{gathered}
\label{eq:gev}
\end{equation}
and the lowest eigenvalue $\Ez$ is an upper bound to the energy of the lowest state with total angular momentum $J$. As basis functions we use Gaussian-type functions, for which the matrix elements $\mathcal{H}_{ab}$ and $\mathcal{N}_{ab}$ are obtained analytically. In what follows, expansions in Gaussian-type basis functions are collectively called the Gaussian Expansion Method (GEM) \cite{Hiyama2003}. Expansions in Gaussian-type basis functions had been widely used as a representative basis-function expansion method before the abbreviation GEM came into use (see, for example, Ref.~\cite{Aoyama1995}). Although there are many computational methods, the representative ones in current use are those called the CG \cite{Suzuki1998,Mitroy2013} and the ISGL \cite{Hiyama2003,Hiyama2012}.

In the CG, the basis function
\begin{equation}
\psi = \mathcal{S}\,\Bigl[\exp\Bigl(-\frac12\sum_{i<j}\frac{r_{ij}^2}{b_{ij}^2}\Bigr)\,\theta_{JM}\Bigr]
\label{eq:cg}
\end{equation}
is used. Here $\mathcal{S}$ is the operator that symmetrizes with respect to the $5! = 120$ permutations of the five atoms. The parameters of the exponential are the range parameters $b_{ij}$ of the 10 pairs $(i,j)$ of atoms that can be chosen from the five atoms, and $b_{ij}$ determines how far apart atoms $i$ and $j$ can be. A single basis function contains the correlations of all 10 pairs simultaneously. The exponent is also a quadratic form in the four relative coordinates that remain after the center of mass is removed, and the 10 parameters $b_{ij}$ represent the 10 components of the $4\times4$ symmetric matrix of its coefficients. The exponential is a function of the interatomic distances only; it is invariant under rotations and has total angular momentum 0. When it is expressed in relative coordinates, however, it contains, through the off-diagonal components of the quadratic form, components in which the orbital angular momenta of the individual relative coordinates are coupled to total angular momentum 0, to all orders (Sec.~\ref{sec:genfun}). The total angular momentum $J$ is carried by the angular part $\theta_{JM}$. $\theta_{JM}$ is expressed by coupling $v^{\,l}\,Y_{lm}(\hat{\bm{v}})$ to total angular momentum $J$ for one or more vectors $\bm{v}$ formed as linear combinations of the relative coordinates; this representation is the GVR \cite{Varga1998,Suzuki2008,Aoyama2012}. For total angular momentum 0, we take $\theta_{00}=1$.

In the GEM other than the CG, such as the ISGL, basis functions in which a Gaussian function and a spherical harmonic are assigned to each Jacobi coordinate are used. For a five-body system, with the four Jacobi coordinates $\bR_1$, $\bR_2$, $\bR_3$, and $\bR_4$, they are
\begin{align}
&\Phi(\boldsymbol{R}_1,\boldsymbol{R}_2,\boldsymbol{R}_3,\boldsymbol{R}_4) \notag\\
&\quad= \phi_{n_1L_1}(R_1)\,\phi_{n_2L_2}(R_2)\,\phi_{n_3L_3}(R_3)\,\phi_{n_4L_4}(R_4) \notag\\
&\qquad\times \Bigl[\bigl[[Y_{L_1}(\hat{\boldsymbol{R}}_1)Y_{L_2}(\hat{\boldsymbol{R}}_2)]_{L_{12}}
   Y_{L_3}(\hat{\boldsymbol{R}}_3)\bigr]_{L_{123}} Y_{L_4}(\hat{\boldsymbol{R}}_4)\Bigr]_{JM}
 \label{eq:isgl_basis}
\end{align}
The radial part for each coordinate is the Gaussian function
\begin{equation}
\phi_{nL}(R) = N_{nL}\,R^{L}\exp\!\left(-R^2/b_n^2\right)
\label{eq:isgl_radial}
\end{equation}
and the angular part is the four spherical harmonics coupled to total angular momentum $J$. $N_{nL}$ is a normalization constant. The basis function is $\psi=\mathcal{S}\Phi$, i.e., $\Phi$ symmetrized with respect to permutations of the atoms. In conventional ISGL calculations \cite{Hiyama2003}, the range parameters for the coordinate $\bR_i$ are taken as $N_i$ values $b_n$ ($n = 1,\dots,N_i$) in geometric progression with common ratio $\gamma_i$ from $b_i^{\min}$ to $b_i^{\max}$,
\begin{equation}
b_n = b_i^{\min}\,\gamma_i^{\,n-1},\qquad \gamma_i = \bigl(b_i^{\max}/b_i^{\min}\bigr)^{1/(N_i-1)}
\label{eq:geom}
\end{equation}

\begin{figure*}[t]
\centering
\includegraphics[width=0.8\textwidth]{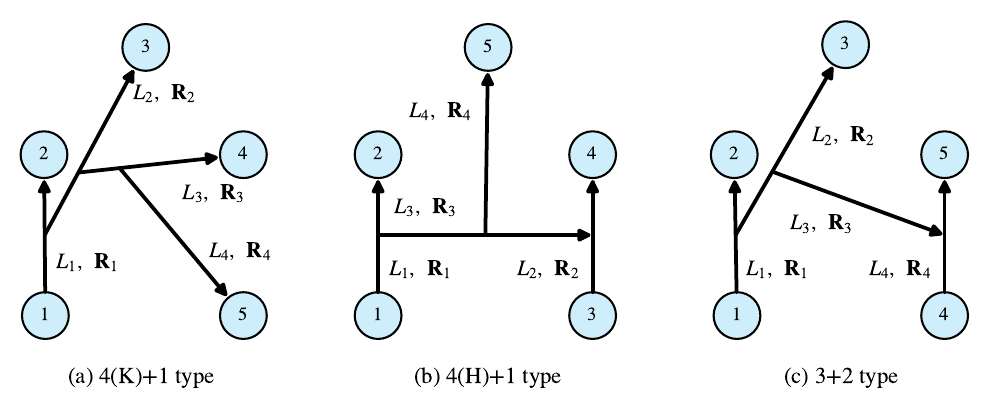}
\caption{Jacobi coordinates of the five-body system. (a) 4(K)+1 type, (b) 4(H)+1 type, and (c) 3+2 type.}
\label{fig:jacobi}
\end{figure*}

There are three types of Jacobi coordinates, shown in Fig.~\ref{fig:jacobi}. The names of the types indicate how the five atoms are divided and connected. The 4(K)+1 and 4(H)+1 types consist of a system of four atoms to which the fifth atom is connected. The four atoms can be connected either by adding the atoms one at a time (K type) or by connecting two pairs (H type), and (K) and (H) distinguish the two. The 3+2 type consists of a system of three atoms and a pair of two atoms connected to each other. In the 4(K)+1 type, $\bR_1$ is the coordinate between atoms 1 and 2, $\bR_2$ between the center of mass of the pair (12) and atom 3, $\bR_3$ between the center of mass of the three atoms (123) and atom 4, and $\bR_4$ between the center of mass of the four atoms (1234) and atom 5. In the 4(H)+1 type, $\bR_1$ is the coordinate between atoms 1 and 2, $\bR_2$ between atoms 3 and 4, $\bR_3$ between the centers of mass of the two pairs, and $\bR_4$ between the center of mass of the four atoms (1234) and atom 5. In the 3+2 type, $\bR_1$ and $\bR_2$ are the same as in the 4(K)+1 type, $\bR_3$ is the coordinate between the center of mass of the three atoms (123) and that of the pair (45), and $\bR_4$ is the coordinate between atoms 4 and 5.

The arrows in Fig.~\ref{fig:jacobi} represent the four Jacobi coordinates $\bR_1$ to $\bR_4$. Each arrow connects two parts, and $L_i$ is the orbital angular momentum of the relative motion of the two parts connected by $\bR_i$. In the 4(K)+1 type, for example, $L_1$ is the angular momentum of the relative motion of atoms 1 and 2, $L_2$ that of the motion of atom 3 relative to the pair (12), $L_3$ that of atom 4 relative to the three atoms (123), and $L_4$ that of atom 5 relative to the four atoms (1234). In the 4(H)+1 and 3+2 types, they are determined in the same way according to the arrows in the figure.

The four angular momenta are coupled successively. $L_1$ and $L_2$ are coupled to $L_{12}$, which is coupled with $L_3$ to $L_{123}$, and finally $L_4$ is coupled to give the total angular momentum $J$.

We call a channel a choice of the type of Jacobi coordinates together with the set of angular momenta $(L_1,L_2,L_{12},L_3,L_{123},L_4)$. For a coordinate that connects a pair of identical atoms, the angular momentum is restricted to even values by the symmetry under exchange of the atoms. The ISGL is one of the methods for obtaining the matrix elements of basis functions of this form; it expresses the angular part as a superposition of Gaussian functions whose centers are shifted infinitesimally (Gaussian lobes) (Appendix~\ref{app:isgl}).

In the CG+GVR, the angular part $\theta_{JM}$ of Eq.~\eqref{eq:cg} is expressed with global vectors $\bm{v}_k=\sum_{i=1}^{4}(u_k)_i\,\bR_i$, which are linear combinations of the relative coordinates \cite{Varga1998,Suzuki2008,Aoyama2012}. The GVR with one, two, and three global vectors is called the SGVR \cite{Varga1998}, the DGVR \cite{Suzuki2008}, and the TGVR \cite{Aoyama2012}, respectively. In this paper, we use four global vectors and call this the Quadruple Global Vector Representation (QGVR). In the QGVR, the basis function before symmetrization is
\begin{align}
&\exp\Bigl(-\frac12\sum_{i,j=1}^{4}A_{ij}\,\bR_i\!\cdot\!\bR_j\Bigr) \notag\\
&\quad\times\Bigl[\bigl[[\mathcal{Y}_{L_1}(\bm{v}_1)\mathcal{Y}_{L_2}(\bm{v}_2)]_{L_{12}}\mathcal{Y}_{L_3}(\bm{v}_3)\bigr]_{L_{123}}\mathcal{Y}_{L_4}(\bm{v}_4)\Bigr]_{JM}
\label{eq:qgvr}
\end{align}
where $\mathcal{Y}_{lm}(\bm{v})=v^{\,l}\,Y_{lm}(\hat{\bm{v}})$ and $A$ is a positive-definite $4\times4$ symmetric matrix; the matrix of coefficients obtained when the exponent of Eq.~\eqref{eq:cg} is written as a quadratic form in the relative coordinates is one such matrix. The basis function of Eq.~\eqref{eq:isgl_basis} is obtained from Eq.~\eqref{eq:qgvr} by taking $A_{ij}=(2/b_i^2)\,\delta_{ij}$ and $(u_k)_i=\delta_{ki}$ and multiplying by the normalization constants. That is, the basis function of Eq.~\eqref{eq:isgl_basis} is the CG+QGVR basis function in which the matrix in the exponent is diagonal on one set of Jacobi coordinates and the four global vectors are those Jacobi coordinates themselves. Its matrix elements can therefore also be obtained by the GVR method (Sec.~\ref{sec:genfun} and Appendix~\ref{app:qgvr}). For four-body systems, in the TGVR \cite{Aoyama2012}, the basis functions with a Gaussian function and a spherical harmonic on each Jacobi coordinate are treated as basis functions in which the matrix in the exponent is diagonal and the global vectors are the Jacobi coordinates themselves. The QGVR of Eq.~\eqref{eq:qgvr} is the extension of this to five-body systems.

In the CG, the exponential of a single basis function has 10 continuous parameters, which are chosen stochastically. The orbital angular momenta of the individual coordinates are not specified as channels but are contained in the off-diagonal components of the quadratic form. In calculations with the basis functions of Eq.~\eqref{eq:isgl_basis}, the correlations between the atoms are expressed by a superposition of channels with different types of Jacobi coordinates and different angular momenta.

\subsection{Unified formulation of the matrix elements of the CG+GVR and the ISGL}
\label{sec:genfun}

The basis functions of Eq.~\eqref{eq:cg} before symmetrization and of Eq.~\eqref{eq:isgl_basis} are obtained from functions of the same form. Consider the following function of the four relative coordinates $\bR_1,\dots,\bR_4$ (one set of Jacobi coordinates) that remain after the center of mass is removed:
\begin{equation}
g(\bse_1,\dots,\bse_4;\Omega)=\exp\Bigl[-\sum_{j,k=1}^{4}\Omega_{jk}\,\bR_j\!\cdot\!\bR_k+\sum_{j=1}^{4}\bse_j\!\cdot\!\bR_j\Bigr]
\label{eq:gen}
\end{equation}
Here $\Omega$ is a positive-definite $4\times4$ symmetric matrix, related to $A$ of Eq.~\eqref{eq:qgvr} by $\Omega=A/2$, and the $\bse_j$ are auxiliary vectors used to extract the angular momenta. $g$ is a function in which the angular momenta are not specified; we call it the generating function below. When $\Omega$ is diagonal ($\Omega_{jk}=\omega_j\delta_{jk}$), setting $\bse_j=2\omega_j\bS_j$ shows that $g$ is the product of Gaussian functions whose centers are shifted by $\bS_j$, $\exp[-\sum_j\omega_j(\bR_j-\bS_j)^2]$, multiplied by a factor that does not depend on the coordinates.

The exponential of the basis function of Eq.~\eqref{eq:cg} corresponds to $\bse_j=0$ and a matrix $\Omega$ with off-diagonal components. Writing the relative coordinate of atoms $i$ and $j$ as $\br_j-\br_i=\sum_kd^{(ij)}_k\bR_k$, the exponential of Eq.~\eqref{eq:cg} is
\begin{equation}
\begin{gathered}
\exp\Bigl(-\frac12\sum_{i<j}\frac{r_{ij}^2}{b_{ij}^2}\Bigr)=g(0,\dots,0;\Omega),\\
\Omega_{kk'}=\sum_{i<j}\frac{d^{(ij)}_k\,d^{(ij)}_{k'}}{2\,b_{ij}^2}
\end{gathered}
\label{eq:cgOmega}
\end{equation}
When the $b_{ij}$ are taken to be positive real numbers, $\Omega$ of Eq.~\eqref{eq:cgOmega} is positive definite. The angular part $\theta_{JM}$ is extracted from the dependence on $\bse_j$ by the projection described next \cite{Varga1998,Suzuki2008,Aoyama2012,Varga1995}. For total angular momentum 0, $\theta_{00}=1$ and no projection is needed.

The basis function of Eq.~\eqref{eq:isgl_basis} is obtained by taking $\Omega$ to be diagonal on one set of Jacobi coordinates ($\Omega_{jk}=\omega_j\delta_{jk}$, $\omega_j=1/b_j^2$) and extracting the angular momentum of each coordinate from the dependence on $\bse_j$. When $g$ is expanded in $\bse_j$, the term of order $l$ in $\bse_j$ contains the product of a polynomial of degree $l$ in $\bR_j$ and a Gaussian function. The operation of extracting from this term the component with angular momentum $(l,m)$ is called the projection and is denoted by $\mathcal{P}_{lm}$. For a single coordinate,
\begin{equation}
\mathcal{P}_{lm}\bigl[e^{-\omega R^2+\bse\cdot\bR}\bigr]=R^{\,l}\,e^{-\omega R^2}\,Y_{lm}(\hat{\bR})
\label{eq:proj}
\end{equation}
and $\Phi$ of Eq.~\eqref{eq:isgl_basis} is obtained by applying the projection to each of the four coordinates, coupling the angular momenta, and normalizing.

From this viewpoint, the difference between the basis functions of Eq.~\eqref{eq:cg} before symmetrization and of Eq.~\eqref{eq:isgl_basis} is whether off-diagonal components are included in $\Omega$, or $\Omega$ is taken to be diagonal on the Jacobi coordinates and the projection is applied to each coordinate.

This difference is also a difference in how the orbital angular momenta of the individual coordinates enter. A factor containing an off-diagonal component of $\Omega$ can be expanded as
\begin{align}
e^{-2\Omega_{jk}\bR_j\cdot\bR_k}&=4\pi\sum_{l=0}^{\infty}\sqrt{2l+1}\;i_l(2\Omega_{jk}R_jR_k) \notag\\
&\quad\times\bigl[Y_l(\hat{\bR}_j)\,Y_l(\hat{\bR}_k)\bigr]_{00}
\label{eq:pw}
\end{align}
where $i_l$ is the modified spherical Bessel function of the first kind. That is, a generating function with a general matrix $\Omega$ contains, even for $\bse_j=0$, components in which coordinates $j$ and $k$ each carry orbital angular momentum $l$ and these are coupled to 0, for all $l$. With four coordinates there are six off-diagonal components, and their product gives components in which the orbital angular momenta of the four coordinates are coupled to total angular momentum 0, with no upper limit on the angular momenta. The weight of each component, however, is fixed by $\Omega$ and cannot be chosen independently. In the basis function of Eq.~\eqref{eq:isgl_basis}, $\Omega$ is diagonal, so these components are absent, and the orbital angular momentum of each coordinate is specified one by one through the projection.

There are several possibilities for the projection onto $Y_{lm}$ (for example, taking $\bse$ to be infinitesimal and summing over a finite number of directions; differentiating with respect to the magnitude of $\bse$ and integrating over its direction; differentiating with respect to the components of $\bse$; recombining Gaussian functions multiplied by powers of the components of the coordinates; integrating over the direction with finite $\bse$; integrating over rotations; or integrating over $\bse$ with a weight), but those mainly used in practice in the GEM are the following (i) and (ii).
\begin{itemize}
\setlength{\itemsep}{0pt}
\item[(i)] Projection by Gaussian lobes (ISGL) \cite{Hiyama2003,Hiyama2012}. $\bse$ is taken to be infinitesimal (when $\Omega$ is diagonal, this corresponds to shifting the center of the Gaussian function infinitesimally), and a weighted sum is taken over a finite number of directions determined by $l$ and $m$.
\item[(ii)] TEP of the GVR \cite{Varga1998,Suzuki2008,Aoyama2012,Varga1995}. The term of order $l$ in the Taylor expansion with respect to the magnitude of $\bse$ is extracted (by differentiating $l$ times and setting the magnitude to 0), and the result is multiplied by $Y_{lm}$ and integrated over the direction of $\bse$.
\end{itemize}
Both (i) and (ii) give the same function of Eq.~\eqref{eq:proj} [Eqs.~\eqref{eqA:isgl} and \eqref{eqB:id}].

Since the projection acts on $\bse_j$ and the integration in the matrix elements is over the coordinates, their order can be interchanged. The matrix elements are therefore obtained by first evaluating the overlap of two generating functions and then applying the projections to it. Of these steps, the evaluation of the overlap of the generating functions does not depend on the method of projection. In what follows, this formulation, in which the matrix elements are obtained by applying the projections to the overlap of the generating functions, is called the Unified Gaussian Expansion Method (UGEM). In the UGEM, the method of projection is not limited to (i) and (ii). Although the expressions here are written for the four relative coordinates of a five-body system, the same procedure holds when the number of particles is changed; only the number of coordinates changes. Writing the vectors of the generating function on the left as $\bse_1,\dots,\bse_4$ and those on the right as $\bse_5,\dots,\bse_8$, the overlap is a Gaussian integral of the form [Eq.~\eqref{eqB:Gres}]
\begin{align}
G(\bse_1,\dots,\bse_8)&=\int d\bR_1\cdots d\bR_4\;g(\bse_1,\dots,\bse_4;\Omega) \notag\\
&\quad\times g(\bse_5,\dots,\bse_8;\Omega') \notag\\
&=\Bigl(\frac{\pi^{4}}{D}\Bigr)^{3/2}\exp\Bigl[\,\sum_{p<q}\rho_{pq}\,\bse_p\!\cdot\!\bse_q+\cdots\Bigr]
\label{eq:Ggen}
\end{align}
Here $D$ is the determinant of the matrix obtained by expressing the matrices in the exponents of the two generating functions in the same coordinates and adding them, and the $\rho_{pq}$ are coefficients determined by $\Omega$, $\Omega'$, and the transformation of the coordinates [Eqs.~\eqref{eqB:B} and \eqref{eqB:rho}]. The omitted terms are proportional to $\bse_p^{\,2}$ and vanish under the projection. Generating functions of the same form are obtained for the kinetic energy and the potential [Eqs.~\eqref{eqB:GT} and \eqref{eqB:Btilde}].

For total angular momentum 0, the matrix elements of the functions of Eq.~\eqref{eq:cg} before symmetrization are given by Eq.~\eqref{eq:Ggen} with $\bse_p=0$, and the overlap is $(\pi^{4}/D)^{3/2}$. The matrix elements of the kinetic energy and the potential are also expressed in terms of the determinant and the inverse of the matrix in the exponent \cite{Suzuki1998,Mitroy2013}. When the total angular momentum is not 0, they are obtained by applying the projections to Eq.~\eqref{eq:Ggen}, as in the case of the basis functions of Eq.~\eqref{eq:isgl_basis} described next.

The matrix elements of the basis functions of Eq.~\eqref{eq:isgl_basis} are obtained by applying eight projections in total, on the left and on the right, to Eq.~\eqref{eq:Ggen}. Let $l_p$ be the orbital angular momentum of coordinate $p$. In both (i) and (ii), the projection retains, among the terms of the expansion of the exponential, those that are of exactly order $l_p$ in each of the eight $\bse_p$. If the term $\bse_p\!\cdot\!\bse_q$ is taken to the power $n_{pq}$, the terms that remain are those satisfying $\sum_{q(\neq p)}n_{pq}=l_p$, and the overlap takes the form [Eqs.~\eqref{eqB:overlap}--\eqref{eqB:ncond}]
\begin{equation}
\begin{gathered}
\bigl\langle\Phi_a\big|\Phi_b\bigr\rangle
=\Bigl(\prod_{p=1}^{8}N_{b_pl_p}\Bigr)\Bigl(\frac{\pi^{4}}{D}\Bigr)^{3/2}\sum_{\{n\}}\mathcal{C}_{\{n\}}\prod_{p<q}\frac{\rho_{pq}^{\,n_{pq}}}{n_{pq}!},\\
\sum_{q\,(\neq p)}n_{pq}=l_p
\end{gathered}
\label{eq:ovgen}
\end{equation}
where $N_{b_pl_p}$ is the normalization constant of the Gaussian function with range parameter $b_p$ and angular momentum $l_p$ [$N_{nL}$ of Eq.~\eqref{eq:isgl_radial}; Eq.~\eqref{eqB:norm}]. In Eq.~\eqref{eq:ovgen}, $D$ and $\rho_{pq}$ are determined by the generating function alone and depend on the range parameters of the Gaussian functions and on the choice of coordinates. The sets of $n_{pq}$ to be summed over are determined solely by the angular momenta $l_p$ of the two channels. Both are common to (i) and (ii). What differs between (i) and (ii) is only how the coefficient $\mathcal{C}_{\{n\}}$, which collects the sums or integrals over the angles of the remaining terms, is evaluated. $\mathcal{C}_{\{n\}}$ depends only on the angular momenta of the two channels. The matrix elements of the symmetrized basis functions are the sums, over the permutations, of the matrix elements with the functions in which the atoms are relabeled (Appendix~\ref{sec:appendix}).

In (i), $\mathcal{C}_{\{n\}}$ is given by the weighted sum $\mathcal{A}_{\{n\}}$ over the finite number of directions of the Gaussian lobes [Eq.~\eqref{eqA:D}], and in (ii) by the integral $\mathcal{O}_{\{n\}}$ over the directions of the eight unit vectors [Eq.~\eqref{eqB:Odef}], as
\begin{equation}
\begin{gathered}
\mathcal{C}_{\{n\}}=2^{\sum_pl_p}\,\mathcal{A}_{\{n\}}=\Bigl(\prod_{p=1}^{8}B_{l_p}\Bigr)\mathcal{O}_{\{n\}},\\
B_l=\frac{(2l+1)!!}{4\pi}
\end{gathered}
\label{eq:AO}
\end{equation}
The first equality corresponds to (i) [Eq.~\eqref{eqA:CA}] and the second to (ii) [Eq.~\eqref{eqB:CO}]. That the two are equal is shown in Appendices~\ref{app:isgl} and \ref{app:qgvr} by rewriting each expression into the other [Eqs.~\eqref{eqA:toQ}, \eqref{eqA:lemma}, and \eqref{eqA:equal}]. $\mathcal{O}_{\{n\}}$ can be integrated analytically and becomes a finite sum of Clebsch--Gordan coefficients [Eq.~\eqref{eqB:O}].

Table~\ref{tab:proj} summarizes how each part of Eq.~\eqref{eq:ovgen} is obtained in (i) and (ii). The first column lists the quantities in Eq.~\eqref{eq:ovgen}, and the second and third columns show how they are obtained in (i) and (ii). The first three rows are common to the two methods, and only the last row differs.

\begin{table*}[t]
\centering
\caption{How each part of Eq.~\eqref{eq:ovgen} is obtained. (i) is the projection by Gaussian lobes (ISGL), and (ii) is the TEP (GVR).}
\label{tab:proj}
\small
\renewcommand{\arraystretch}{1.25}
\begin{tabular}{p{42mm}p{52mm}p{52mm}}
\toprule
Quantity in Eq.~\eqref{eq:ovgen} & (i) ISGL & (ii) GVR \\
\midrule
Determinant $D$ & \multicolumn{2}{p{104mm}}{Same in (i) and (ii); determined by the overlap of the generating functions [Eq.~\eqref{eq:Ggen}]} \\
Coefficients $\rho_{pq}$ & \multicolumn{2}{p{104mm}}{Same in (i) and (ii); determined by the overlap of the generating functions [Eq.~\eqref{eq:Ggen}]} \\
Sets of $n_{pq}$ summed over & \multicolumn{2}{p{104mm}}{Same in (i) and (ii); the sets satisfying $\sum_{q(\neq p)}n_{pq}=l_p$} \\
Angular coefficient $\mathcal{C}_{\{n\}}$ & From the weighted sum $\mathcal{A}_{\{n\}}$ over a finite number of directions [Eq.~\eqref{eqA:D}], through Eq.~\eqref{eq:AO} & From the integral $\mathcal{O}_{\{n\}}$ over the directions, through Eq.~\eqref{eq:AO}; $\mathcal{O}_{\{n\}}$ is a sum of Clebsch--Gordan coefficients [Eq.~\eqref{eqB:O}] \\
\bottomrule
\end{tabular}
\end{table*}

We also confirm numerically that (i) and (ii) give the same values. Table~\ref{tab:num} lists matrix elements obtained by evaluating the expressions of Appendix~\ref{sec:appendix} numerically in double precision with Python. The only difference between (i) and (ii) is how the angular coefficients $\mathcal{C}_{\{n\}}$ are evaluated. They were obtained from the sum over the Gaussian lobes [Eqs.~\eqref{eqA:D} and \eqref{eqA:CA}] for (i) and from the sum of the Clebsch--Gordan coefficients [Eqs.~\eqref{eqB:O} and \eqref{eqB:CO}] for (ii). The other expressions [Eqs.~\eqref{eqB:B}--\eqref{eqB:ncond}, \eqref{eqB:kin}, and \eqref{eqB:Btilde}--\eqref{eqB:Hab}] are computed in the same way for (i) and (ii). The rewritings of Eqs.~\eqref{eqA:toQ} and \eqref{eqA:equal} were not used. $a$ and $b$ are the channel numbers of the basis functions on the left and on the right; the numbering is that of Table~\ref{tab:isgl_L} in Sec.~\ref{sec:isgl}. Five pairs with different types of Jacobi coordinates and different angular momenta were chosen. The range parameters of the basis functions, in the order of the coordinates $\bR_1$, $\bR_2$, $\bR_3$, and $\bR_4$, were 1, 2, 3, and 4~\AA\ on the left and 2, 3, 4, and 5~\AA\ on the right. The three columns are the matrix elements of the overlap, the kinetic energy, and the potential of Eq.~\eqref{eq:V} between the basis functions symmetrized with respect to permutations of the atoms [Eqs.~\eqref{eqB:Nab} and \eqref{eqB:Hab}]. For each pair, the upper row is the value from (i) and the lower row that from (ii). The angular coefficients of (i) and (ii) agree to the digits representable in double precision (the differences relative to the largest coefficient are $2\times10^{-16}$ to $4\times10^{-15}$). The three matrix elements also agree to 15--16 digits, and only the last one or two digits differ. These differences arise in the last digits of double-precision floating-point arithmetic and are not due to a difference between the expressions. The values in the table are given to 16 digits.

In other words, in precise few-body calculations, the GVR, developed mainly by Suzuki and co-workers, and the ISGL, developed mainly by Hiyama and co-workers, are identical up to the overlap of the generating functions [Eq.~\eqref{eq:Ggen}] as far as the matrix elements of the basis functions of Eq.~\eqref{eq:isgl_basis} are concerned, and differ only in how the angular coefficients $\mathcal{C}_{\{n\}}$ are evaluated. Consequently, the techniques for choosing basis functions that have been developed on each side (the SVM, in which the range parameters are chosen stochastically; range parameters in geometric progression; the superposition of channels with different types of Jacobi coordinates; and so on) can be combined with either way of calculating the matrix elements, and the subroutines for the angular coefficients can be interchanged through Eq.~\eqref{eq:AO}. Moreover, since the ISGL projection does not rely on $\Omega$ being diagonal, extended ISGL calculations in which off-diagonal components are included in $\Omega$, as in the CG, can be carried out.

\subsection{Extensions of the SVM}
\label{sec:svmext}

The basis function of Eq.~\eqref{eq:cg} has 10 continuous parameters $b_{ij}$. The SVM \cite{Varga1994,Suzuki1998,Varga1995,Kukulin1977} is a method in which candidates are generated with these parameters determined by random numbers, and those that lower the energy are adopted as basis functions (for example, the $b_{ij}$ are drawn from random numbers that are uniform in the logarithm in the range from 0.35~\AA\ to 120~\AA).

In the conventional SVM, candidates are examined one at a time \cite{Suzuki1998,Aoyama2026CANDAR}. When $N$ basis functions have been selected, Eq.~\eqref{eq:gev} is diagonalized with the $N+1$ basis functions obtained by adding one candidate, and the lowest eigenvalue $\Ez(N+1)$ is obtained. By the variational principle, $\Ez(N+1)$ is not higher than $\Ez(N)$. If the energy gain exceeds a preset criterion $E_{\mathrm{criterion}}$,
\begin{equation}
\Ez(N)-\Ez(N+1) > E_{\mathrm{criterion}},
\label{eq:crit}
\end{equation}
the candidate is adopted; otherwise it is discarded and the next candidate is generated. When the acceptance rate decreases, $E_{\mathrm{criterion}}$ is reduced (for example, starting from $10^{-5}$~K and lowering it by one order of magnitude at a time). The number of trials needed to adopt one basis function is not known in advance and increases as the energy approaches convergence. Since the trials are performed sequentially, the calculation can be carried out on a single computer.

\subsubsection{Parallel SVM}
\label{sec:svm}

In the Parallel SVM \cite{Aoyama2026CANDAR}, $N_{\mathrm{para}}$ candidates (for example, 300) are generated in one step, the lowest eigenvalue obtained by adding each of them is evaluated independently, and the candidate that lowers the energy most is adopted if it satisfies Eq.~\eqref{eq:crit}. If it does not, $N_{\mathrm{para}}$ new candidates are generated. One step of the Parallel SVM corresponds to performing $N_{\mathrm{para}}$ trials of the conventional SVM at once and choosing the best candidate among them; for $N_{\mathrm{para}}=1$ it is the conventional SVM itself. As long as $N_{\mathrm{para}}$ is sufficiently larger than the number of trials that the conventional SVM needs to adopt one basis function, the best candidate almost always satisfies Eq.~\eqref{eq:crit}, and the criterion does not come into play. The criterion is needed in the final stage of convergence. There, adding any candidate hardly lowers the energy. Without the criterion, one basis function would still be adopted at every step, so that basis functions that are almost expressible as superpositions of the existing ones would keep being added, the linear dependence would grow, and the calculation would break down. As in the conventional SVM, the criterion prevents this.
\begin{table*}[t]
\centering
\caption{Matrix elements calculated with (i) the projection by Gaussian lobes in the ISGL (Appendix~\ref{app:isgl}) and (ii) the TEP in the GVR (Appendix~\ref{app:qgvr}).}
\label{tab:num}
\footnotesize
\begin{tabular}{rrl lll}
\toprule
$a$ & $b$ & & Overlap & Kinetic energy (K) & Potential (K) \\
\midrule
1 & 3 & (i) & $3.007651494534915\times10^{2}$ & $4.572910791739581\times10^{3}$ & $6.026558464631354\times10^{5}$ \\
 & & (ii) & $3.007651494534915\times10^{2}$ & $4.572910791739582\times10^{3}$ & $6.026558464631356\times10^{5}$ \\
\addlinespace[3pt]
4 & 7 & (i) & $2.388448510502528\times10^{1}$ & $7.291031822516121\times10^{2}$ & $3.172691001520737\times10^{4}$ \\
 & & (ii) & $2.388448510502529\times10^{1}$ & $7.291031822516118\times10^{2}$ & $3.172691001520736\times10^{4}$ \\
\addlinespace[3pt]
11 & 22 & (i) & $9.790319505881854$ & $3.224592254083911\times10^{2}$ & $1.084074789245686\times10^{4}$ \\
 & & (ii) & $9.790319505881850$ & $3.224592254083910\times10^{2}$ & $1.084074789245686\times10^{4}$ \\
\addlinespace[3pt]
27 & 31 & (i) & $1.819674977203895\times10^{1}$ & $7.115584712940378\times10^{2}$ & $1.586303251034102\times10^{4}$ \\
 & & (ii) & $1.819674977203893\times10^{1}$ & $7.115584712940373\times10^{2}$ & $1.586303251034100\times10^{4}$ \\
\addlinespace[3pt]
36 & 43 & (i) & $3.086457109017118\times10^{1}$ & $1.264949156246127\times10^{3}$ & $2.665387072521708\times10^{4}$ \\
 & & (ii) & $3.086457109017114\times10^{1}$ & $1.264949156246126\times10^{3}$ & $2.665387072521706\times10^{4}$ \\
\bottomrule
\end{tabular}
\end{table*}

Since the evaluations of the $N_{\mathrm{para}}$ candidates are independent of one another, they can be executed simultaneously. In that case, the time for one step is about the same as that for one trial of the conventional SVM, and the time needed to adopt one basis function is the same as, or shorter than, in the conventional SVM. In the calculation for four $^4$He atoms in Ref.~\cite{Aoyama2026CANDAR}, the conventional SVM had not reached the target energy after 20000 trials, whereas the Parallel SVM with $N_{\mathrm{para}}=100$ came within 0.001~K of the target energy in 1499 steps. The parallel efficiency when the evaluations of the candidates were distributed over 100 nodes was 93.6\%.

Increasing $N_{\mathrm{para}}$ allows the same energy to be reached with fewer basis functions. In the calculation for five $^4$He atoms in Ref.~\cite{Aoyama2026CANDAR}, the number of basis functions when the target energy was reached was 1973 for $N_{\mathrm{para}}=100$ and 1701 for $N_{\mathrm{para}}=300$. A smaller number of basis functions $N$ also means that less memory is needed to store the matrices (proportional to $N^2$).

On the other hand, the number of candidates evaluated to adopt one basis function is at least $N_{\mathrm{para}}$ in the Parallel SVM, which is larger than in the conventional SVM. In the four-atom calculation above, the 1499 steps correspond to about 150000 evaluations \cite{Aoyama2026CANDAR}. On a computer that can evaluate the $N_{\mathrm{para}}$ candidates simultaneously, the time required is shortened as described above, but the total number of evaluations needed to adopt the same number of basis functions is larger than in the conventional SVM.

Each time the number of basis functions has increased by a fixed amount, basis functions whose removal hardly raises the energy are removed (for example, each time the number has increased by 50, those whose removal raises the energy by only $10^{-9}$~K are removed). This operation is called trimming \cite{AoyamaBVM}. Its purpose is to avoid retaining basis functions that are almost expressible as superpositions of the others. The lowest eigenvalue is obtained without diagonalization (Sec.~\ref{sec:eig}).

\subsubsection{Two-stage SVM (Parallel SVM$^{+}$)}
\label{sec:svmplus_method}

Most of the $N_{\mathrm{para}}$ candidates generated from random numbers in one step of the Parallel SVM hardly lower the energy. The Parallel SVM evaluates all candidates, including these.

In the two-stage SVM (SVM$^{+}$) \cite{Aoyama2025ICCSA}, the candidates are taken from a set of basis functions selected in advance, instead of being generated from random numbers. This set is called the pool. The calculation is carried out in two stages. In the first stage, several Parallel SVM calculations with different random-number sequences are run until the energy has converged to some extent (for example, 10 calculations, each up to $N=3000$), and the basis functions that remain at the end of each calculation are combined to form the pool. In the second stage, $N_{\mathrm{para}}$ basis functions that have not yet been adopted are taken from the pool as candidates, and basis functions are selected by the same procedure as in Sec.~\ref{sec:svm}, including the trimming. Adopted basis functions are removed from the pool, and candidates that were not adopted remain in it. Basis functions removed by the trimming are not returned to the pool. In what follows, this calculation, in which the Parallel SVM is used in both stages, is called the Parallel SVM$^{+}$.

Every basis function in the pool was adopted in the first stage as one that lowers the energy. Therefore, for the same number of candidates evaluated, the energy is lowered more readily than with candidates generated from random numbers. The first stage amounts to a calculation that selects good candidates in advance. The pool may be much smaller than the whole set of candidates generated from random numbers, but if it is too small, there is no room for selection in the second stage. Increasing the number of first-stage runs enlarges the pool, but its effect is expected to saturate gradually. Since the computational cost of the first stage increases in proportion to the number of runs, we used 10 runs in this paper.

In Ref.~\cite{Aoyama2025ICCSA}, for the system of three $^4$He atoms, SVM calculations in which 625 basis functions with range parameters in the geometric progression of Eq.~\eqref{eq:geom} were used as candidates were performed 1000 times with different orders of examining the candidates. All calculations reached almost the same energy, and the number of adopted basis functions ranged from 68 to 146. When the 119 basis functions adopted in total by the two calculations with the fewest basis functions were used as the pool and selected again, the same energy was obtained with 54 basis functions. On the other hand, some of the reselection calculations ended at an energy higher by 0.002~K.

\subsection{Calculation of the ground-state energy by an iterative method without diagonalization}
\label{sec:eig}

In the Parallel SVM and the Parallel SVM$^{+}$, the lowest eigenvalue for the $N+1$ basis functions obtained by adding a candidate is required for each candidate. If Eq.~\eqref{eq:gev} were diagonalized for each candidate, a computation proportional to $N^3$ would be needed per candidate. In the Parallel SVM and Parallel SVM$^{+}$ calculations of this paper, no diagonalization is performed, and the method of Ref.~\cite{AoyamaBVM}, whose cost is proportional to $N^2$, is used.

The overlap matrix $\mathcal{N}$ is Cholesky-decomposed, and the coefficient vector $\bm{c}$ is transformed into $\bm{\eta}$:
\begin{equation}
\mathcal{N}=\mathcal{L}\mathcal{L}^{T},\qquad \bm{\eta}=\mathcal{L}^{T}\bm{c}.
\label{eq:chol}
\end{equation}
Here $\mathcal{L}$ is a lower triangular matrix. Equation~\eqref{eq:gev} then becomes the ordinary eigenvalue problem
\begin{equation}
\hat{\mathcal{H}}\,\bm{\eta}=E\,\bm{\eta},\qquad \hat{\mathcal{H}}=\mathcal{L}^{-1}\mathcal{H}\mathcal{L}^{-T}
\label{eq:hhat}
\end{equation}
and the lowest eigenvalue is the minimum of the Rayleigh quotient,
\begin{equation}
\Ez=\min_{\bm{\eta}\neq0}\frac{\bm{\eta}^{T}\hat{\mathcal{H}}\,\bm{\eta}}{\bm{\eta}^{T}\bm{\eta}}
\label{eq:rq}
\end{equation}
This minimum is obtained by iterations of the Locally Optimal Block Preconditioned Conjugate Gradient (LOBPCG) method \cite{Knyazev2001}. $\hat{\mathcal{H}}$ is not formed explicitly; only its action on a vector is evaluated. One iteration consists of one multiplication of a vector by $\hat{\mathcal{H}}$, whose cost is proportional to $N^2$.

The quantities carried over from step to step are $\mathcal{L}$ and the ground-state vector $\bm{c}_0$. The Cholesky decomposition of the $(N+1)$-dimensional overlap matrix that includes a normalized candidate $\chi$ is obtained from its overlaps $n_a=\langle\psi_a|\chi\rangle$ with the adopted basis functions $\psi_a$, simply by adding one row to $\mathcal{L}$:
\begin{equation}
\begin{gathered}
\begin{pmatrix}\mathcal{N}&\bm{n}\\ \bm{n}^{T}&1\end{pmatrix}
=\begin{pmatrix}\mathcal{L}&0\\ \bm{y}^{T}&l\end{pmatrix}
\begin{pmatrix}\mathcal{L}^{T}&\bm{y}\\ 0&l\end{pmatrix},\\
\bm{y}=\mathcal{L}^{-1}\bm{n},\qquad l^{2}=1-\bm{y}^{T}\bm{y}.
\end{gathered}
\label{eq:bchol}
\end{equation}
A candidate with $l^2$ close to 0 is almost linearly dependent on the adopted basis functions and is discarded. As the starting point of the iteration, we take the vector obtained by embedding the current ground state in $N+1$ dimensions,
\begin{equation}
\bm{\eta}_0=\begin{pmatrix}\mathcal{L}^{T}\bm{c}_0\\ 0\end{pmatrix}
\label{eq:warm}
\end{equation}
Since adding one basis function changes the ground state only slightly, the starting vector is close to the solution, and it has been confirmed numerically that the number of iterations hardly depends on $N$ \cite{AoyamaBVM}. In the calculations of this paper, the number of iterations tended to decrease as the energy converged. Consequently, both the evaluation of one candidate and the update of $\mathcal{L}$ and $\bm{c}_0$ after adoption require only computations proportional to $N^2$. The same iteration is also used for the trimming described in Sec.~\ref{sec:svm}.

Because the SVM repeatedly solves, as many times as there are candidates, a problem in which one basis function is added to the adopted ones, this method is well suited to the SVM.

\section{Ground state of five $^4$He atoms: comparison of the CG+GVR and the ISGL}
\label{sec:results}

In this section, taking the ground state of five $^4$He atoms with total angular momentum 0 as an example, we present calculations in the following order. First, we present a typical CG+SGVR calculation, in which the basis functions of Eq.~\eqref{eq:cg} are selected with the SVM (Sec.~\ref{sec:cggvr}). Next, we present a typical ISGL calculation, in which the range parameters of the basis functions of Eq.~\eqref{eq:isgl_basis} are taken in geometric progression, and examine the convergence of the energy as channels are added successively (Sec.~\ref{sec:isgl}). These two calculations differ not only in how the matrix elements are obtained but also in how the basis functions are chosen and in the model space. Through the off-diagonal components of the matrix in the exponent, the CG+SGVR basis functions also contain components of channels with high angular momenta that are not included in the ISGL calculation. Therefore, to compare the two under the same conditions, we apply the SVM to the ISGL calculation (Sec.~\ref{sec:isglsvm}) and, further, perform a CG+QGVR calculation with basis functions of the same form [Eq.~\eqref{eq:isgl_basis}] and the same channels as in the ISGL calculation, and confirm that the energies and the eigenfunctions of the two calculations agree (Sec.~\ref{sec:isglgvr}).

\subsection{Energy with the CG+SGVR}
\label{sec:cggvr}

The range parameters $b_{ij}$ of the candidates were drawn, independently for each of the 10 pairs $(i,j)$ of atoms that can be chosen from the five atoms, from random numbers that are uniform in the logarithm in the range from 0.35~\AA\ to 120~\AA. The number of candidates per step was $N_{\mathrm{para}}=300$, and the 300 candidates were evaluated simultaneously on GPUs. $E_{\mathrm{criterion}}$ was started at $10^{-5}$~K and lowered by one order of magnitude each time candidates satisfying Eq.~\eqref{eq:crit} became hard to find. For the first 100 basis functions, however, 10000 candidates were generated for each basis function, and the best of them was adopted. Trimming was performed each time the number of basis functions had increased by 50, and basis functions whose removal raised the energy by only $10^{-9}$~K were removed. Candidates for which $l^2$ of Eq.~\eqref{eq:bchol} was smaller than $10^{-10}$ were discarded.

\subsubsection{Difference in the energy due to the random-number sequence}
\label{sec:runs}

\begin{figure}[t]
\centering
\includegraphics[width=\columnwidth]{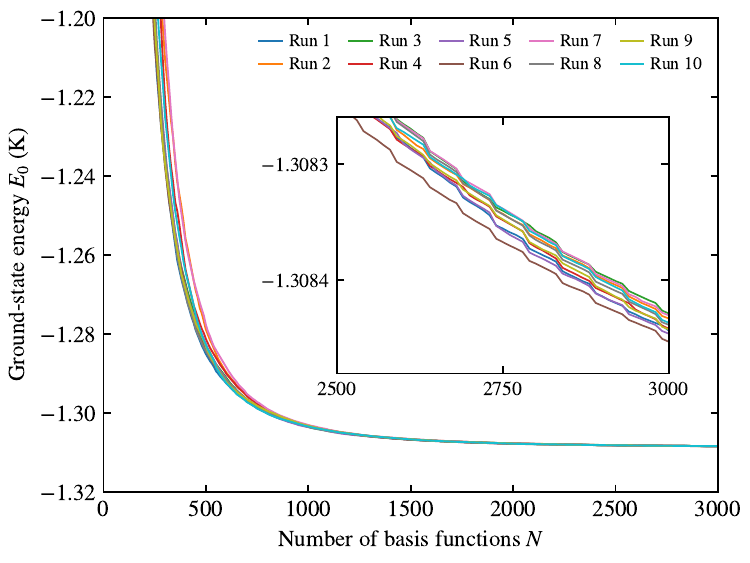}
\caption{Ground-state energy $\Ez$ versus the number $N$ of adopted basis functions in 10 independent calculations with different random-number sequences. The inset is an enlargement of $N = 2500$--$3000$.}
\label{fig:runs}
\end{figure}

Figure~\ref{fig:runs} shows the ground-state energy $\Ez$ as a function of the number $N$ of adopted basis functions for 10 independent calculations (Run~1 to Run~10) that differ only in the random-number sequence. Where the number of basis functions is reduced by trimming and the same $N$ is passed twice, the second value is shown. Since the range parameters $b_{ij}$ are determined by continuous random numbers, the set of adopted basis functions differs from calculation to calculation, and no basis function is common to the 10 calculations.

While $N$ is small, the 10 curves are separated, but they approach one another as $N$ increases. The spread among the 10 curves is smaller than $0.001$~K for $N \ge 840$ and smaller than $0.0001$~K for $N \ge 2000$, and it is $0.00002$~K at $N = 3000$ (from $-1.30843$~K to $-1.30845$~K). To the fourth decimal place, the energy does not depend on the random-number sequence. Since Gaussian basis functions are not mutually orthogonal and one basis function can be almost replaced by a superposition of others \cite{Aoyama2026CANDAR,Aoyama2025ICCSA}, the ground state can be represented equally well by different sets of basis functions.

Since adding a basis function enlarges the variational space, $\Ez$ does not rise. Although it may rise slightly at a trimming, every curve decreases with $N$ and gradually flattens. As a measure of the degree of flattening, when the energy gain over an increase of 100 basis functions becomes smaller than $\varepsilon$,
\begin{equation}
\Ez(N-100) - \Ez(N) < \varepsilon ,
\label{eq:conv}
\end{equation}
and does not exceed $\varepsilon$ thereafter, we say that convergence to $\varepsilon$ has been reached. The 10 calculations reach convergence to $0.01$~K at $N = 550$--$620$, to $0.001$~K at $N = 1100$--$1180$, and to $0.0001$~K at $N = 2120$--$2300$.

The inset shows an enlargement of the range from $N = 2500$ to $3000$. The 10 curves can be distinguished on this scale and are still decreasing in this range (convergence to $0.00001$~K has not been reached at $N = 3000$). For the later comparison with the ISGL calculations, we next use the Parallel SVM$^{+}$ to examine the energy to further digits.

\subsubsection{Acceleration of the convergence by the two-stage SVM (Parallel SVM$^{+}$)}
\label{sec:svmplus}

\begin{figure}[t]
\centering
\includegraphics[width=\columnwidth]{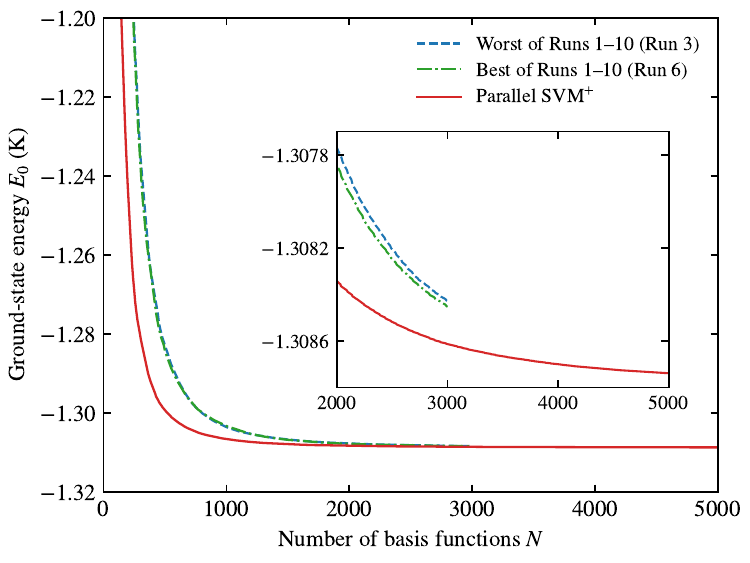}
\caption{Ground-state energy $\Ez$ versus the number of basis functions $N$ for the Parallel SVM$^{+}$ (solid line) and for the calculations with the highest (dashed line) and the lowest (dash-dotted line) energy at $N = 3000$ among the 10 calculations of Fig.~\ref{fig:runs}. The inset is an enlargement of $N = 2000$--$5000$.}
\label{fig:svmplus}
\end{figure}

Figure~\ref{fig:svmplus} shows, as the solid line, the ground-state energy $\Ez$ obtained with the Parallel SVM$^{+}$ as a function of the number of basis functions $N$. In the Parallel SVM$^{+}$ calculation, the 30000 basis functions at $N=3000$ of the 10 calculations of Fig.~\ref{fig:runs} were used as the pool, basis functions were reselected by the same procedure with $N_{\mathrm{para}}=300$, and the calculation was carried out up to $N = 5000$. The dashed and dash-dotted lines are, among the 10 calculations of Fig.~\ref{fig:runs}, those with the highest (Run~3) and the lowest (Run~6) energy at $N = 3000$.

The Parallel SVM$^{+}$ curve lies below both the dashed and the dash-dotted lines at every $N$ in the range of the figure. The difference between the Parallel SVM$^{+}$ and these two is $0.003$~K at $N = 1000$, $0.0005$--$0.0006$~K at $N = 2000$, and $0.0002$~K at $N = 3000$. At $N = 3000$, Run~3 gives $-1.30843$~K, Run~6 gives $-1.30845$~K, and the Parallel SVM$^{+}$ gives $-1.30861$~K. The Parallel SVM$^{+}$ reaches at $N = 2274$ the value that Run~6 obtains at $N = 3000$.

This difference is due to the quality of the candidates. In the calculations of Fig.~\ref{fig:runs}, each time a basis function is adopted, the one that lowers the energy most is chosen from candidates generated from random numbers. Many of the candidates generated from random numbers hardly lower the energy. The 30000 candidates of the Parallel SVM$^{+}$ are all basis functions that were chosen in this way in the calculations of Fig.~\ref{fig:runs}. Because the Parallel SVM$^{+}$ takes as candidates only basis functions that have already been chosen once and selects from them those that lower the energy most, it reaches a lower energy at the same $N$.

The Parallel SVM$^{+}$ reaches convergence to $0.01$~K at $N = 435$, to $0.001$~K at $N = 844$, to $0.0001$~K at $N = 1694$, and to $0.00001$~K at $N = 3434$. The inset shows an enlargement of the range from $N = 2000$ to $5000$. The value at $N = 5000$ is $\Ez = -1.30874$~K.

For the three curves of Fig.~\ref{fig:svmplus}, we also examined the variance of the energy and the virial theorem, which are necessary conditions for convergence, as well as $\langle T\rangle$, $\langle V\rangle$, and $\rrms$. Table~\ref{tab:variance} lists the values at $N = 1000$, $2000$, and $3000$, together with those at $N = 5000$ for the Parallel SVM$^{+}$. The variance of the energy is
\begin{equation}
\sigma^2 = \langle H^2\rangle - \langle H\rangle^2
\label{eq:variance}
\end{equation}
which vanishes for an exact eigenstate. For $\langle H^2\rangle$, we use the matrix elements of $H^2$,
\begin{align}
\langle\psi_a|H^2|\psi_b\rangle
&=\langle T\psi_a|T\psi_b\rangle+\langle T\psi_a|V\psi_b\rangle \notag\\
&\quad+\langle V\psi_a|T\psi_b\rangle+\langle V\psi_a|V\psi_b\rangle
\label{eq:H2}
\end{align}
where $T$ is the kinetic energy with the center-of-mass motion removed and $V=\sum_{i<j}V(r_{ij})$ is the potential energy; $\langle T\rangle$ and $\langle V\rangle$ are their expectation values. Furthermore, with
\begin{equation}
\langle W\rangle = \Bigl\langle \sum_{i<j} r_{ij}\,\frac{dV(r_{ij})}{dr_{ij}} \Bigr\rangle
\label{eq:W}
\end{equation}
the virial theorem
\begin{equation}
2\langle T\rangle = \langle W\rangle
\label{eq:virial}
\end{equation}
holds for an exact eigenstate. Unlike $\Ez$, $\sigma^2$ and $2\langle T\rangle - \langle W\rangle$ are not guaranteed to approach 0 monotonically with $N$. $2\langle T\rangle - \langle W\rangle$ is a signed quantity, and its sign may change along the way.

$\rrms$ is the root-mean-square radius, that is, the root-mean-square distance of the atoms from their center of mass $\bR$; with $A$ ($=5$) the number of atoms,
\begin{equation}
\rrms = \Bigl\langle \frac{1}{A}\sum_{i=1}^{A} (\boldsymbol{r}_i - \boldsymbol{R})^2 \Bigr\rangle^{1/2}
\label{eq:rrms}
\end{equation}
The four terms of Eq.~\eqref{eq:H2} and the matrix elements needed for the expectation values in Eqs.~\eqref{eq:W} and \eqref{eq:rrms} are Gaussian integrals of the same kind as the overlap matrix elements and are all obtained analytically.

\begin{table*}[t]
\caption{Energy $\Ez$, variance of the energy $\sigma^2$, check of the virial theorem, and root-mean-square radius $\rrms$ at $N = 1000$, $2000$, $3000$, and $5000$. Each row corresponds to a curve in Fig.~\ref{fig:svmplus}.}
\label{tab:variance}
\setlength{\tabcolsep}{8pt}
\centering
\renewcommand{\arraystretch}{1.1}
\begin{tabular}{clcccccc}
\toprule
$N$ & & $\Ez$ (K) & $\sigma^2$ (K$^2$) & $\langle T\rangle$ (K) & $\langle V\rangle$ (K) & $2\langle T\rangle - \langle W\rangle$ (K) & $\rrms$ (\AA) \\
\midrule
1000 & Run 3 & $-1.30364$ & $4.3998$ & $4.71837$ & $-6.02201$ & $-0.00082$ & $4.9276$ \\
     & Run 6 & $-1.30333$ & $4.8945$ & $4.71678$ & $-6.02011$ & $\phantom{-}0.00152$ & $4.9275$ \\
     & Parallel SVM$^{+}$ & $-1.30664$ & $1.9311$ & $4.73935$ & $-6.04599$ & $-0.00352$ & $4.9200$ \\
\addlinespace[5pt]
2000 & Run 3 & $-1.30777$ & $0.9179$ & $4.74650$ & $-6.05427$ & $-0.00054$ & $4.9192$ \\
     & Run 6 & $-1.30785$ & $0.8511$ & $4.74710$ & $-6.05495$ & $-0.00031$ & $4.9192$ \\
     & Parallel SVM$^{+}$ & $-1.30834$ & $0.4340$ & $4.75047$ & $-6.05881$ & $-0.00009$ & $4.9181$ \\
\addlinespace[5pt]
3000 & Run 3 & $-1.30843$ & $0.3420$ & $4.75102$ & $-6.05945$ & $-0.00008$ & $4.9182$ \\
     & Run 6 & $-1.30845$ & $0.3209$ & $4.75128$ & $-6.05973$ & $-0.00002$ & $4.9181$ \\
     & Parallel SVM$^{+}$ & $-1.30861$ & $0.1804$ & $4.75222$ & $-6.06084$ & $-0.00012$ & $4.9179$ \\
\addlinespace[5pt]
5000 & Parallel SVM$^{+}$ & $-1.30874$ & $0.0599$ & $4.75307$ & $-6.06181$ & $-0.00006$ & $4.9178$ \\
\bottomrule
\end{tabular}
\end{table*}

The variance decreases with $N$. For Run~3 and Run~6, it is $4.4$~K$^2$ and $4.9$~K$^2$ at $N = 1000$, and $0.34$~K$^2$ and $0.32$~K$^2$ at $N = 3000$. For the Parallel SVM$^{+}$, it is $1.9$~K$^2$ at $N = 1000$, $0.18$~K$^2$ at $N = 3000$, and $0.060$~K$^2$ at $N = 5000$. At the same $N$, the variance for the Parallel SVM$^{+}$ is about half that for Run~3 and Run~6.

The magnitude of $2\langle T\rangle - \langle W\rangle$ is $0.0008$--$0.0035$~K at $N = 1000$, $0.0001$--$0.0005$~K at $N = 2000$, and about $0.0001$~K or less at $N = 3000$ and $5000$. Its ratio to $\langle T\rangle = 4.75$~K is $3\times10^{-5}$ or less at $N = 3000$ and $5000$.

$\langle T\rangle$ and $\langle V\rangle$ are $4.75$~K and $-6.06$~K, and $\Ez$ is the $-1.31$~K that remains as their sum. $\rrms$ is $4.92$--$4.93$~\AA\ at $N = 1000$, $4.918$--$4.919$~\AA\ for $N \ge 2000$, and $4.9178$~\AA\ for the Parallel SVM$^{+}$ at $N = 5000$.

\subsection{Energy with the conventional ISGL}
\label{sec:isgl}

Table~\ref{tab:isgl_L} lists the 44 channels used in the ISGL calculation. No.\ is the serial number of the channel. The type is the type of Jacobi coordinates (Fig.~\ref{fig:jacobi}): 4(K)+1 denotes four atoms connected one at a time, to which the fifth atom is connected; 4(H)+1 denotes four atoms formed by connecting two pairs, to which the fifth atom is connected; and 3+2 denotes three atoms and two atoms connected to each other. $L_1$ to $L_4$ are the orbital angular momenta of the four Jacobi coordinates; $L_1$ and $L_2$ are coupled to $L_{12}$, which is coupled with $L_3$ to $L_{123}$, and finally $L_4$ is coupled to give total angular momentum 0.

The channels are divided into five groups according to the number of coordinates with nonzero angular momentum and its magnitude. [0000] denotes the channels in which the angular momenta of all four coordinates are 0. Since the total angular momentum is 0, when some coordinate carries nonzero angular momentum, at least two coordinates do. [11]$_0$ and [22]$_0$ denote the channels in which two coordinates carry angular momentum 1 or 2 and the other two carry 0. [112]$_0$ and [222]$_0$ denote the channels in which three coordinates carry nonzero angular momentum. The larger the number of coordinates with nonzero angular momentum, the higher the energy of the channel and the smaller its effect on the ground-state energy tends to be.

\begin{table}[t]
\caption{Orbital angular momenta of the channels in the five-body ISGL calculation. The channels are divided into five groups according to the number of coordinates with nonzero angular momentum and its magnitude.}
\label{tab:isgl_L}
\centering
\footnotesize
\setlength{\tabcolsep}{3.4pt}
\renewcommand{\arraystretch}{0.88}
\begin{tabular}{rl rrrrrr}
\toprule
No. & type & $L_1$ & $L_2$ & $L_{12}$ & $L_3$ & $L_{123}$ & $L_4$ \\
\midrule
\multicolumn{8}{l}{[0000]} \\
1 & 4(K)+1 & 0 & 0 & 0 & 0 & 0 & 0 \\
2 & 3+2 & 0 & 0 & 0 & 0 & 0 & 0 \\
3 & 4(H)+1 & 0 & 0 & 0 & 0 & 0 & 0 \\
\addlinespace[5pt]
\multicolumn{8}{l}{[11]$_0$} \\
4 & 4(K)+1 & 0 & 1 & 1 & 1 & 0 & 0 \\
5 & 4(K)+1 & 0 & 1 & 1 & 0 & 1 & 1 \\
6 & 4(K)+1 & 0 & 0 & 0 & 1 & 1 & 1 \\
7 & 3+2 & 0 & 1 & 1 & 1 & 0 & 0 \\
8 & 4(H)+1 & 0 & 0 & 0 & 1 & 1 & 1 \\
\addlinespace[5pt]
\multicolumn{8}{l}{[22]$_0$} \\
9 & 4(K)+1 & 2 & 2 & 0 & 0 & 0 & 0 \\
10 & 4(K)+1 & 2 & 0 & 2 & 2 & 0 & 0 \\
11 & 4(K)+1 & 2 & 0 & 2 & 0 & 2 & 2 \\
12 & 4(K)+1 & 0 & 2 & 2 & 2 & 0 & 0 \\
13 & 4(K)+1 & 0 & 2 & 2 & 0 & 2 & 2 \\
14 & 4(K)+1 & 0 & 0 & 0 & 2 & 2 & 2 \\
15 & 3+2 & 2 & 2 & 0 & 0 & 0 & 0 \\
16 & 3+2 & 2 & 0 & 2 & 2 & 0 & 0 \\
17 & 3+2 & 2 & 0 & 2 & 0 & 2 & 2 \\
18 & 3+2 & 0 & 2 & 2 & 2 & 0 & 0 \\
19 & 3+2 & 0 & 2 & 2 & 0 & 2 & 2 \\
20 & 3+2 & 0 & 0 & 0 & 2 & 2 & 2 \\
21 & 4(H)+1 & 2 & 2 & 0 & 0 & 0 & 0 \\
22 & 4(H)+1 & 2 & 0 & 2 & 2 & 0 & 0 \\
23 & 4(H)+1 & 2 & 0 & 2 & 0 & 2 & 2 \\
24 & 4(H)+1 & 0 & 0 & 0 & 2 & 2 & 2 \\
\addlinespace[5pt]
\multicolumn{8}{l}{[112]$_0$} \\
25 & 4(K)+1 & 2 & 1 & 1 & 1 & 0 & 0 \\
26 & 4(K)+1 & 2 & 1 & 1 & 0 & 1 & 1 \\
27 & 4(K)+1 & 2 & 0 & 2 & 1 & 1 & 1 \\
28 & 4(K)+1 & 0 & 2 & 2 & 1 & 1 & 1 \\
29 & 4(K)+1 & 0 & 1 & 1 & 2 & 1 & 1 \\
30 & 4(K)+1 & 0 & 1 & 1 & 1 & 2 & 2 \\
31 & 3+2 & 2 & 1 & 1 & 1 & 0 & 0 \\
32 & 3+2 & 0 & 1 & 1 & 1 & 2 & 2 \\
33 & 4(H)+1 & 2 & 0 & 2 & 1 & 1 & 1 \\
\addlinespace[5pt]
\multicolumn{8}{l}{[222]$_0$} \\
34 & 4(K)+1 & 2 & 2 & 2 & 2 & 0 & 0 \\
35 & 4(K)+1 & 2 & 2 & 2 & 0 & 2 & 2 \\
36 & 4(K)+1 & 2 & 0 & 2 & 2 & 2 & 2 \\
37 & 4(K)+1 & 0 & 2 & 2 & 2 & 2 & 2 \\
38 & 3+2 & 2 & 2 & 2 & 2 & 0 & 0 \\
39 & 3+2 & 2 & 2 & 2 & 0 & 2 & 2 \\
40 & 3+2 & 2 & 0 & 2 & 2 & 2 & 2 \\
41 & 3+2 & 0 & 2 & 2 & 2 & 2 & 2 \\
42 & 4(H)+1 & 2 & 2 & 2 & 2 & 0 & 0 \\
43 & 4(H)+1 & 2 & 2 & 2 & 0 & 2 & 2 \\
44 & 4(H)+1 & 2 & 0 & 2 & 2 & 2 & 2 \\
\bottomrule
\end{tabular}
\end{table}

Table~\ref{tab:isgl_b} lists the parameters of the radial part for each channel. On the coordinate $\bR_i$, we place $N_i$ Gaussian functions whose range parameters $b$ are in geometric progression from $b_i^{\min}$ to $b_i^{\max}$. Channels with the same parameters are collected in one row. $N_{\mathrm{chan}}$ is the number of basis functions of one channel and is equal to $N_1 N_2 N_3 N_4$. In the 4(H)+1 type, however, some sets become the same function when the pairs (12) and (34) are interchanged, and $N_{\mathrm{chan}}$ is the number with these removed.

In the three [0000] channels, 10 Gaussian functions were placed on each coordinate. The range parameters run from 0.7~\AA\ to 15~\AA\ for the 4(K)+1 type (channel 1) and the 4(H)+1 type (channel 3), and from 0.5~\AA\ to 12~\AA\ for the 3+2 type (channel 2). Only for $\bR_4$ of the 4(K)+1 type, 18 functions were placed from 0.9~\AA\ to 120~\AA, because range parameters up to large distances were needed for the convergence of the energy. This is consistent with the fact that, in the systems of three and four $^4$He atoms, excited states in which one atom extends to large distances are known just below the 2+1 and 3+1 thresholds, respectively \cite{HiyamaKamimura2012}. In the other 41 channels, the number of functions is the same for the four coordinates, and the range parameters run from 1.4~\AA\ to 6.0~\AA. The number of functions takes three values: 7, 5, and 4. These parameters are not fully optimized, but were determined by varying the first and last terms of the geometric progression and the number of Gaussian functions and examining the convergence of the energy.

\begin{table*}[t]
\caption{Number $N_i$ of Gaussian functions and range of the range parameters (\AA) for the channels of Table~\ref{tab:isgl_L}, and the number $N_{\mathrm{chan}}$ of basis functions of each channel.}
\label{tab:isgl_b}
\centering
\footnotesize
\setlength{\tabcolsep}{4pt}
\renewcommand{\arraystretch}{1.15}
\begin{tabular}{l rrr rrr rrr rrr r}
\toprule
No. & $N_1$ & $b_1^{\min}$ & $b_1^{\max}$ & $N_2$ & $b_2^{\min}$ & $b_2^{\max}$ & $N_3$ & $b_3^{\min}$ & $b_3^{\max}$ & $N_4$ & $b_4^{\min}$ & $b_4^{\max}$ & $N_{\mathrm{chan}}$ \\
\midrule
1 & 10 & 0.7 & 15.0 & 10 & 0.7 & 15.0 & 10 & 0.7 & 15.0 & 18 & 0.9 & 120.0 & 18000 \\
2 & 10 & 0.5 & 12.0 & 10 & 0.5 & 12.0 & 10 & 0.5 & 12.0 & 10 & 0.5 & 12.0 & 10000 \\
3 & 10 & 0.7 & 15.0 & 10 & 0.7 & 15.0 & 10 & 0.7 & 15.0 & 10 & 0.7 & 15.0 & 5500 \\
4, 7--9, 15, 21 & 7 & 1.4 & 6.0 & 7 & 1.4 & 6.0 & 7 & 1.4 & 6.0 & 7 & 1.4 & 6.0 & 2401$^{\mathrm{a}}$ \\
5, 6, 10--14, 16--20, 22--24 & 5 & 1.4 & 6.0 & 5 & 1.4 & 6.0 & 5 & 1.4 & 6.0 & 5 & 1.4 & 6.0 & 625$^{\mathrm{b}}$ \\
25--44 & 4 & 1.4 & 6.0 & 4 & 1.4 & 6.0 & 4 & 1.4 & 6.0 & 4 & 1.4 & 6.0 & 256$^{\mathrm{c}}$ \\
\bottomrule
\end{tabular}

\vspace{4pt}
\begin{minipage}{0.84\textwidth}\raggedright\footnotesize
$^{\mathrm{a}}$ 1029 for channel 8 and 1372 for channel 21.

$^{\mathrm{b}}$ 375 for channel 24.

$^{\mathrm{c}}$ 160 for channel 42 and 160 for channel 43.

\vspace{2pt}
$N_{\mathrm{chan}}$ is the value per channel. For channels 3, 8, 21, 24, 42, and 43 of the 4(H)+1 type, the sets that become the same function under the interchange of the pairs (12) and (34) are removed, so that $N_{\mathrm{chan}}$ is smaller than $N_1 N_2 N_3 N_4$.
\end{minipage}
\end{table*}

Table~\ref{tab:isgl_energy} lists the ground-state energy $\Ez$ obtained as the channels are added in the order of their numbers in Table~\ref{tab:isgl_L}. Each row is a calculation with all the channels whose numbers are given in the first column, and the second column gives the channels newly added relative to the row above. Channels 1 to 8 were added one at a time, and the subsequent ones group by group as in Table~\ref{tab:isgl_L}. $N$ is the number of basis functions used, and $\Delta E$ is the energy gain relative to the row above. The matrix elements were calculated with the expressions of Appendix~\ref{app:isgl}, and Eq.~\eqref{eq:gev} was solved by ordinary diagonalization with canonical orthogonalization (ScaLAPACK). The threshold for removing the components with zero eigenvalue in the canonical orthogonalization was set to $10^{-12}$ for the eigenvalues of the overlap matrix with its diagonal elements normalized to 1.

Table~\ref{tab:isgl_energy} first shows that most of the ground-state energy is obtained with the three [0000] channels, in which all angular momenta are 0. The value with these three is $-1.30466$~K, which differs from the value with the 44 channels by $0.0038$~K (0.3\%). Even within the [0000] channels, however, one type of Jacobi coordinates is not sufficient. Channel 1 of the 4(K)+1 type alone gives $-0.8024$~K, which is higher by as much as $0.5$~K, and $-1.30$~K is reached only when channel 2 of the 3+2 type is added. The energy gain on adding channel 3 of the 4(H)+1 type is $0.0029$~K.

Next, the remaining $0.0038$~K is almost exhausted by [11]$_0$ and [22]$_0$, in which two coordinates carry angular momentum. The energy gain is $0.0015$~K for the five [11]$_0$ channels and $0.0022$~K for the 16 [22]$_0$ channels. When [112]$_0$ and [222]$_0$, in which three coordinates carry angular momentum, are then added in turn, the energy gain is $0.00001$~K for each. $\Delta E$ in Table~\ref{tab:isgl_energy} is the energy gain when new channels are added to the state solved with the channels included up to that row. That channels with higher angular momenta contribute less to the energy can be understood from a perturbative viewpoint. Let $|1\rangle$ be the ground state solved with the channels included so far, and $E_1=\langle 1|H|1\rangle$ its energy. Let $E_c=\langle c|H|c\rangle$ be the expectation value of the Hamiltonian in a state $|c\rangle$ of the channel to be added (orthogonalized to $|1\rangle$ and normalized). When the coupling is weak ($|\langle 1|H|c\rangle|\ll E_c-E_1$), the energy gain on adding this state is approximately $|\langle 1|H|c\rangle|^2/(E_c-E_1)$. Since $E_c$ becomes higher as the angular momenta of the channel become higher, the denominator becomes larger and the energy gain tends to be smaller. The energy gain when the number of coordinates carrying angular momentum is increased from two to three is $0.00001$~K.

Within [11]$_0$, $0.0013$~K of the gain of $0.0015$~K comes from channel 4, which was added first, and the gains from channels 5 to 8 are $0.0001$~K or less. Since a coordinate that connects a pair of identical atoms cannot carry odd angular momentum, the coordinates that carry angular momentum 1 in [11]$_0$ are limited to those that do not connect a pair. Channels that differ only in where the angular momentum is placed are considered to represent almost the same space after symmetrization with respect to permutations of the atoms, and once one of them has been added, adding the rest hardly lowers the energy. The gain for [22]$_0$ is larger than that for [11]$_0$ because in [22]$_0$ a coordinate that connects a pair can also carry angular momentum 2, and the number of channels is larger.

The value with all 44 channels is $\Ez = -1.30846$~K. The CG+SGVR+Parallel SVM$^{+}$ value is $\Ez = -1.30874$~K with 5000 basis functions (Table~\ref{tab:variance}), which is lower by $0.00028$~K than the ISGL value with $N = 59558$. Considering that the gain on adding [112]$_0$ or [222]$_0$ is about $0.00001$~K, it appears difficult for the ISGL value to catch up with the CG+SGVR value even if the number of channels is increased. This difference seems to be due not so much to the difference in the form of the basis functions as to the use of the SVM in the CG+SGVR calculation. In the SVM, the range parameters of the radial basis functions are chosen from continuous values, so that there is more freedom than when the range parameters are fixed in geometric progression, and the optimization proceeds through the procedure of adopting basis functions. Since the SVM can also be applied to basis functions of the form of Eq.~\eqref{eq:isgl_basis}, we present ISGL+SVM results in the next subsection.

\begin{table*}[t]
\caption{Ground-state energy $\Ez$ with the ISGL as the channels are added in the order of their numbers in Table~\ref{tab:isgl_L}. $N$ is the number of basis functions, and $\Delta E$ is the energy gain relative to the row above.}
\label{tab:isgl_energy}
\setlength{\tabcolsep}{8pt}
\centering
\renewcommand{\arraystretch}{1.2}
\begin{tabular}{llrcc}
\toprule
Channels & Added & \multicolumn{1}{c}{$N$} & $\Ez$ (K) & $\Delta E$ (K) \\
\midrule
1       &  & 18000 & $-0.80239$ &  \\
1--2    & channel 2 & 28000 & $-1.30179$ & $0.49941$ \\
1--3    & channel 3 & 33500 & $-1.30466$ & $0.00287$ \\
\addlinespace[5pt]
1--4    & channel 4 & 35901 & $-1.30597$ & $0.00131$ \\
1--5    & channel 5 & 36526 & $-1.30609$ & $0.00011$ \\
1--6    & channel 6 & 37151 & $-1.30614$ & $0.00006$ \\
1--7    & channel 7 & 39552 & $-1.30619$ & $0.00005$ \\
1--8    & channel 8 & 40581 & $-1.30621$ & $0.00002$ \\
\addlinespace[5pt]
1--24   & channels 9--24 ([22]$_0$) & 54630 & $-1.30843$ & $0.00223$ \\
1--33   & channels 25--33 ([112]$_0$) & 56934 & $-1.30845$ & $0.00001$ \\
1--44   & channels 34--44 ([222]$_0$) & 59558 & $-1.30846$ & $0.00001$ \\
\bottomrule
\end{tabular}
\end{table*}

\subsection{Energy with the ISGL combined with the SVM}
\label{sec:isglsvm}

We performed ISGL+SVM calculations. The basis functions are those of Eq.~\eqref{eq:isgl_basis}, the channels are the 44 channels of Table~\ref{tab:isgl_L}, and the matrix elements are calculated with the expressions of Appendix~\ref{app:isgl}. The candidates are generated as follows. First, one channel is chosen by a random number. Convergence is expected to be faster if the probability of choosing a channel is made smaller for channels with higher angular momenta and higher energies. In this calculation, it was simply taken to be proportional to the number of basis functions $N_{\mathrm{chan}}$ of that channel in the calculation of the preceding subsection (Table~\ref{tab:isgl_b}). Next, the range parameters of the four coordinates are drawn, independently for each coordinate, from random numbers that are uniform in the logarithm. The range is from $b_i^{\min}-0.1$~\AA\ to $b_i^{\max}+5$~\AA\ of that channel in Table~\ref{tab:isgl_b}. The rest of the procedure is the same as in the CG+SGVR calculation of Sec.~\ref{sec:cggvr}. Ten calculations with different random-number sequences (Run~1 to Run~10) were each carried out up to $N=3000$, and, with the 30000 basis functions at $N=3000$ of these calculations as the pool, a Parallel SVM$^{+}$ calculation (ISGL+Parallel SVM$^{+}$) was carried out up to $N=5000$.

The 10 calculations with different random-number sequences reach convergence to $0.0001$~K, in the sense of Eq.~\eqref{eq:conv}, at $N=1914$--$2084$. The energies at $N=3000$ all lie in the range from $-1.30845$~K to $-1.30848$~K (from $-1.30843$~K to $-1.30845$~K in the CG+SGVR calculations, Sec.~\ref{sec:runs}).

Table~\ref{tab:isglsvm_E} lists the ground-state energy $\Ez$ obtained with the Parallel SVM$^{+}$ for several numbers of basis functions $N$. The second column is the ISGL+Parallel SVM$^{+}$ and the third column the CG+SGVR+Parallel SVM$^{+}$ (Fig.~\ref{fig:svmplus}). The last row is the ISGL value of the preceding subsection. The ISGL+Parallel SVM$^{+}$ value becomes lower at $N=2000$ than the ISGL value of $-1.30846$~K with 59558 basis functions. The value at $N=5000$ is $-1.30869$~K, which is lower than the ISGL value by $0.00023$~K, with one twelfth of the number of basis functions. Since the memory required to store the matrices is proportional to the square of the number of basis functions, the memory is reduced to about 1/140 (from 28~GB to 0.2~GB per matrix in double precision). Because the number of basis functions increases with the number of particles, the reduction of memory is a great advantage.

The difference from the CG+SGVR+Parallel SVM$^{+}$ value of $-1.30874$~K was $0.00028$~K for the ISGL, a difference in the fourth decimal place. For the ISGL+Parallel SVM$^{+}$, the difference is $0.00005$~K, which is reduced to a difference in the fifth decimal place. Both values are obtained with 5000 basis functions selected by the same procedure. Channels with a coordinate carrying angular momentum 3 or higher are not included in the ISGL and ISGL+Parallel SVM$^{+}$ calculations. The CG+SGVR basis functions also contain the components of these channels through the off-diagonal components of $\Omega$ [Eq.~\eqref{eq:pw}]. The remaining difference may be due to this difference in the model space.

Table~\ref{tab:isglsvm_chan} lists the fractions of the number of basis functions that belong to each group of channels in Table~\ref{tab:isgl_L}. The column ``ISGL'' gives the fractions in the ISGL calculation of the preceding subsection. In the calculations of this subsection, the candidates are generated with these fractions. The column ``ISGL+SVM'' gives the fractions for the 30000 basis functions at $N=3000$ of the 10 calculations with different random-number sequences, and the column ``ISGL+Parallel SVM$^{+}$'' those for the 5000 basis functions that represent the final wave function. Since the fractions of the candidates were set provisionally by us, the fractions of the adopted basis functions change from them toward the fractions actually needed to represent the wave function. Among the 5000 basis functions of the ISGL+Parallel SVM$^{+}$, the fraction of [22]$_0$ is 44.1\%, almost twice the 23.6\% in the ISGL. The fraction of [0000] decreases from 56.2\% to 42.0\%, and that of [11]$_0$ from 11.9\% to 5.9\%.

\begin{table}[t]
\caption{Number of basis functions $N$ and ground-state energy $\Ez$ (K) for the ISGL+Parallel SVM$^{+}$ and the CG+SGVR+Parallel SVM$^{+}$ (Fig.~\ref{fig:svmplus}). The last row is the ISGL (Table~\ref{tab:isgl_energy}).}
\label{tab:isglsvm_E}
\setlength{\tabcolsep}{8pt}
\centering
\renewcommand{\arraystretch}{1.15}
\begin{tabular}{rcc}
\toprule
\multicolumn{1}{c}{$N$} & \shortstack{ISGL+\\Parallel SVM$^{+}$} & \shortstack{CG+SGVR+\\Parallel SVM$^{+}$} \\
\midrule
1000 & $-1.30746$ & $-1.30664$ \\
2000 & $-1.30847$ & $-1.30834$ \\
3000 & $-1.30861$ & $-1.30861$ \\
4000 & $-1.30867$ & $-1.30870$ \\
5000 & $-1.30869$ & $-1.30874$ \\
\midrule
59558 & \multicolumn{2}{l}{$-1.30846$\quad ISGL only} \\
\bottomrule
\end{tabular}
\end{table}

\begin{table}[t]
\caption{Fractions (\%) of the number of basis functions in each group of channels (Table~\ref{tab:isgl_L}).}
\label{tab:isglsvm_chan}
\setlength{\tabcolsep}{5pt}
\centering
\renewcommand{\arraystretch}{1.15}
\begin{tabular}{llrrr}
\toprule
Group & Channels & ISGL & ISGL+SVM & \shortstack{ISGL+\\Parallel SVM$^{+}$} \\
\midrule
{[0000]} & 1--3 & 56.2 & 50.3 & 42.0 \\
{[11]$_0$} & 4--8 & 11.9 & 8.5 & 5.9 \\
{[22]$_0$} & 9--24 & 23.6 & 35.0 & 44.1 \\
{[112]$_0$} & 25--33 & 3.9 & 2.4 & 2.8 \\
{[222]$_0$} & 34--44 & 4.4 & 3.9 & 5.2 \\
\bottomrule
\end{tabular}
\end{table}

\subsection{Verification of the equivalence of the CG+QGVR and the ISGL}
\label{sec:isglgvr}

For the same basis functions [Eq.~\eqref{eq:isgl_basis}, the 44 channels of Table~\ref{tab:isgl_L}], we compare the ISGL+SVM calculation with the CG+QGVR calculation, which is the same as the ISGL+SVM calculation with the expressions of this paper. The code used for the ISGL+SVM calculation is based on the ISGL code written by Hiyama, to which we have made modifications for speeding up the calculation (MPI, GPU, and SVM); we have confirmed that it reproduces the results of the original code. The matrix elements of the CG+QGVR calculation are obtained from the expressions of Appendix~\ref{app:qgvr}, and are the same as the ISGL matrix elements from the expressions of Appendix~\ref{app:isgl} (Sec.~\ref{sec:genfun}, Table~\ref{tab:num}). The code written by Hiyama, on the other hand, has a different origin, and numerical differences in the lower digits are expected from differences such as the order of summation. The SVM procedure after the matrix elements is the same in the two calculations and is the same as in the preceding subsection. The same random-number sequences were used for the two calculations. Ten calculations with different random-number sequences (Run~1 to Run~10) were each carried out up to $N = 3000$. The calculations are in double precision.

First, we compare the matrix elements. The difference between the matrix elements from the two codes is expressed as the value relative to the magnitude of the diagonal elements,
\begin{equation}
\begin{gathered}
\delta\mathcal{N}_{ab}=\frac{\bigl|\mathcal{N}^{\mathrm{ISGL}}_{ab}-\mathcal{N}^{\mathrm{QGVR}}_{ab}\bigr|}{\sqrt{\mathcal{N}_{aa}\,\mathcal{N}_{bb}}},\\
\delta\mathcal{H}_{ab}=\frac{\bigl|\mathcal{H}^{\mathrm{ISGL}}_{ab}-\mathcal{H}^{\mathrm{QGVR}}_{ab}\bigr|}{\sqrt{|\mathcal{H}_{aa}\,\mathcal{H}_{bb}|}}
\end{gathered}
\label{eq:dNH}
\end{equation}
Table~\ref{tab:isglgvr_me} lists its maximum. The first row is the comparison for the matrix elements of all pairs, including the diagonal ones ($3000\times3001/2=4501500$ elements), of the 3000 basis functions selected in the ISGL+SVM calculation of Run~1. The second row is the comparison for matrix elements with 20 sets of range parameters drawn from random numbers for each of the 990 pairs that can be formed from the 44 channels. ``Number'' is the number of matrix elements compared, and the two columns on the right are the maxima of $\delta\mathcal{N}_{ab}$ for the overlap and of $\delta\mathcal{H}_{ab}$ for the Hamiltonian. In both comparisons, the differences are $3\times10^{-13}$ or less. Differences of this size in double precision between codes of different origins are within what is normally expected.

\begin{table*}[t]
\centering
\caption{Maximum of the difference [Eq.~\eqref{eq:dNH}] between the matrix elements from the ISGL code and the QGVR code.}
\label{tab:isglgvr_me}
\renewcommand{\arraystretch}{1.15}
\begin{tabular}{p{72mm}rcc}
\toprule
Matrix elements compared & Number & $\delta\mathcal{N}_{ab}$ & $\delta\mathcal{H}_{ab}$ \\
\midrule
All pairs of the 3000 basis functions of the ISGL+SVM of Run~1 & 4501500 & $2.8\times10^{-14}$ & $5.4\times10^{-14}$ \\
990 pairs of the 44 channels, 20 sets of range parameters & 19800 & $7.3\times10^{-14}$ & $2.5\times10^{-13}$ \\
\bottomrule
\end{tabular}
\end{table*}

That the two sets of expressions give the same values has been confirmed in Sec.~\ref{sec:genfun} (Table~\ref{tab:num}), and the matrix elements from the two codes of different origins also agree with differences of this size (Table~\ref{tab:isglgvr_me}). The equivalence of the CG+QGVR and the ISGL is already sufficiently confirmed at this stage. In what follows, as a further check, we confirm that the results after selecting basis functions with the SVM and obtaining the eigenvalue are also numerically the same. Even if the matrix elements agree, however, the two calculations do not necessarily select the same basis functions up to $N = 3000$. This is because, as described below, slight numerical differences are expected to change the selection of basis functions in some cases.

Since the two calculations use the same random-number sequence, the candidates at each step are also the same as long as the same basis functions have been adopted. The SVM obtains, for each candidate, the lowest eigenvalue when it is added, and adopts the candidate with the lowest value if it satisfies Eq.~\eqref{eq:crit}. In the double-precision calculations, even while the same basis functions are being selected, the eigenvalues obtained in the two calculations differ slightly, and $\Ez$ differs by up to $2\times10^{-10}$~K. At a step where the difference between the eigenvalues of the lowest and the second-lowest candidates is comparable to or smaller than this difference, their order can be interchanged between the two calculations, in which case a different candidate is adopted. In the trimming as well, if there is a basis function for which the rise of the energy on its removal is very close to the threshold value of $10^{-9}$~K, whether it is removed differs between the two calculations. Once a different basis function has been selected, the adopted basis functions differ thereafter, so that the same candidate is evaluated differently, and the two calculations go on to select different basis functions. The possibility that this happens at a single step is small, but since there are several thousand decisions up to $N = 3000$, the possibility remains that it happens somewhere.

Table~\ref{tab:isglgvr} lists the results of the 10 calculations. $N_{\mathrm{same}}$ is the last $N$ up to which the two calculations selected the same basis functions in the same order. The column ``First difference'' gives the kind of decision at which a difference first appeared between the two calculations: ``adoption'' means that a different candidate was adopted, and ``trimming'' means that the number of basis functions removed in a trimming differed by one. The two columns on the right are $\Ez$ at $N = 3000$. To show the difference between the two calculations, the values in this table are given to the sixth decimal place.

\begin{table*}[t]
\centering
\caption{Comparison of the ISGL+SVM (Appendix~\ref{app:isgl}) and the CG+QGVR (Appendix~\ref{app:qgvr}) calculations. Ground-state energy $\Ez$ at $N = 3000$.}
\label{tab:isglgvr}
\setlength{\tabcolsep}{8pt}
\renewcommand{\arraystretch}{1.1}
\begin{tabular}{rrlcc}
\toprule
Run & $N_{\mathrm{same}}$ & First difference & $\Ez$ (K), ISGL+SVM & $\Ez$ (K), CG+QGVR \\
\midrule
1 & 800 & trimming & $-1.308466$ & $-1.308466$ \\
2 & 1403 & adoption & $-1.308481$ & $-1.308474$ \\
3 & 959 & adoption & $-1.308467$ & $-1.308472$ \\
4 & 2445 & adoption & $-1.308476$ & $-1.308473$ \\
5 & 950 & trimming & $-1.308480$ & $-1.308468$ \\
6 & 963 & adoption & $-1.308470$ & $-1.308464$ \\
7 & 1186 & adoption & $-1.308473$ & $-1.308476$ \\
8 & 1860 & adoption & $-1.308461$ & $-1.308455$ \\
9 & 1161 & adoption & $-1.308456$ & $-1.308453$ \\
10 & 2250 & trimming & $-1.308454$ & $-1.308455$ \\
\bottomrule
\end{tabular}
\end{table*}

In all 10 calculations, the basis functions selected by the two calculations diverged between $N = 800$ and $2445$. However, the difference in $\Ez$ at $N = 3000$ between the two methods is $0.000012$~K or less, which is within the spread among different random-number sequences (about $0.00003$~K). In double precision, the energies of the two methods agree within this spread.

Table~\ref{tab:isglgvr_plus} lists $\Ez$ obtained when the Parallel SVM$^{+}$ calculation is carried out up to $N = 5000$. The column ISGL+Parallel SVM$^{+}$ is the calculation of Sec.~\ref{sec:isglsvm}; in the column CG+QGVR+Parallel SVM$^{+}$, the pool consists of the 30000 basis functions at $N=3000$ of the 10 CG+QGVR calculations of Table~\ref{tab:isglgvr}, and the matrix elements are obtained with the expressions of Appendix~\ref{app:qgvr}. $\Ez$ of the two calculations agrees to within $0.00001$~K for $N \ge 2000$, and at $N = 5000$ both give $-1.30869$~K.

\begin{table}[t]
\centering
\caption{Ground-state energy $\Ez$ (K) with the Parallel SVM$^{+}$ in the ISGL+Parallel SVM$^{+}$ (Appendix~\ref{app:isgl}) and the CG+QGVR+Parallel SVM$^{+}$ (Appendix~\ref{app:qgvr}) calculations.}
\label{tab:isglgvr_plus}
\setlength{\tabcolsep}{8pt}
\renewcommand{\arraystretch}{1.1}
\begin{tabular}{rcc}
\toprule
\multicolumn{1}{c}{$N$} & \shortstack{ISGL+\\Parallel SVM$^{+}$} & \shortstack{CG+QGVR+\\Parallel SVM$^{+}$} \\
\midrule
1000 & $-1.30746$ & $-1.30750$ \\
2000 & $-1.30847$ & $-1.30846$ \\
3000 & $-1.30861$ & $-1.30861$ \\
4000 & $-1.30867$ & $-1.30867$ \\
5000 & $-1.30869$ & $-1.30869$ \\
\bottomrule
\end{tabular}
\end{table}

To examine whether the divergence of the selected basis functions is due to the numerical error of the double-precision calculations, for Run~1, for which the divergence occurred earliest in double precision, the two calculations were carried out in quadruple precision from the beginning up to $N = 3000$. The quadruple-precision calculations were performed on CPUs, without GPUs. In quadruple precision, the numerical error is far smaller, and it is therefore expected not to affect the decisions. Indeed, in quadruple precision, the two calculations select the same basis functions in the same order up to $N = 3000$. The numbers of basis functions removed in the 59 trimmings are also all the same. In the trimming at $N = 800$, where the difference appeared in double precision, both calculations remove six basis functions in quadruple precision (in double precision, the ISGL+SVM removed six and the CG+QGVR five).

Table~\ref{tab:isglgvr_quad} lists $\Ez$ for Run~1. The two columns on the left are the quadruple-precision calculations and the two on the right the double-precision calculations, each for the ISGL+SVM and the CG+QGVR. As in the figure of Sec.~\ref{sec:runs}, $\Ez$ in the table is the value when that $N$ is reached again after basis functions have been removed by trimming. The values in this table are given to the ninth decimal place. The two quadruple-precision columns have the same value at every $N$. The two double-precision columns differ from $N = 800$ on. $\Ez$ when $N = 800$ is first reached is the same in the four calculations ($-1.301642595$~K); in the trimming that follows, only the double-precision CG+QGVR calculation removes a different number of basis functions, and from there on it selects different basis functions. The double-precision ISGL+SVM calculation selects the same basis functions as the quadruple-precision calculations up to $N = 800$ and diverges from them as well afterward. $\Ez$ at $N = 3000$ lies within $0.000007$~K in the four calculations. In quadruple precision, the ISGL+SVM and the CG+QGVR select the same basis functions from the same random-number sequence and give the same $\Ez$. Since the basis functions and the matrix elements are the same, the eigenfunctions are also the same.

\begin{table*}[t]
\centering
\caption{Ground-state energy $\Ez$ (K) for Run~1 in the ISGL+SVM (Appendix~\ref{app:isgl}) and the CG+QGVR (Appendix~\ref{app:qgvr}) calculations in quadruple and double precision.}
\label{tab:isglgvr_quad}
\setlength{\tabcolsep}{8pt}
\renewcommand{\arraystretch}{1.1}
\begin{tabular}{rcccc}
\toprule
$N$ & \multicolumn{2}{c}{Quadruple precision} & \multicolumn{2}{c}{Double precision} \\
 & ISGL+SVM & CG+QGVR & ISGL+SVM & CG+QGVR \\
\midrule
500 & $-1.285778936$ & $-1.285778936$ & $-1.285778936$ & $-1.285778936$ \\
800 & $-1.301742228$ & $-1.301742228$ & $-1.301742228$ & $-1.301718720$ \\
1000 & $-1.304819821$ & $-1.304819821$ & $-1.304888855$ & $-1.304906464$ \\
1500 & $-1.307312708$ & $-1.307312708$ & $-1.307315897$ & $-1.307356419$ \\
2000 & $-1.308041921$ & $-1.308041921$ & $-1.308024920$ & $-1.308048741$ \\
2500 & $-1.308318732$ & $-1.308318732$ & $-1.308324632$ & $-1.308322747$ \\
3000 & $-1.308459194$ & $-1.308459194$ & $-1.308465886$ & $-1.308465591$ \\
\bottomrule
\end{tabular}
\end{table*}

\section{Summary and conclusions}
\label{sec:summary}

In this paper, the CG and the ISGL, which have developed independently as the two representative methods of precise calculations with Gaussian basis functions, have been unified in a single formulation (UGEM), and their equivalence has been shown for five-body systems, both analytically and numerically. For four-body systems, the basis functions written in partial waves for each Jacobi coordinate have been expressed as CG+TGVR basis functions \cite{Aoyama2012}. When this is extended to five-body systems, the basis function of Eq.~\eqref{eq:isgl_basis} used in the ISGL calculations is the CG+QGVR basis function [Eq.~\eqref{eq:qgvr}] in which the matrix in the exponent is diagonal on one set of Jacobi coordinates and the four global vectors are those Jacobi coordinates themselves. The matrix elements of the two are obtained from the overlap of the same generating function [Eq.~\eqref{eq:Ggen}], and the only difference is the projection, a limiting operation in the ISGL and the TEP in the GVR, which give the same angular coefficients [Eq.~\eqref{eq:AO}]. The two are therefore equivalent not only for converged solutions but also for each individual basis function. Although we have shown this for five-body systems in this paper, the procedure of obtaining the matrix elements from the generating function by projection does not depend on the number of particles and is not limited to five-body systems.

We confirmed this in calculations of the ground state of five $^4$He atoms. The matrix elements from the two sets of expressions agreed to the digits representable in double precision (Table~\ref{tab:num}). Furthermore, the matrix elements from the code based on the ISGL code written by Hiyama and from the CG+QGVR code, which extends the TGVR formulation \cite{Aoyama2012} to five-body systems, agreed with differences of $3\times10^{-13}$ or less (Table~\ref{tab:isglgvr_me}). This shows that the CG+GVR code developed by the present author and the ISGL code developed by Hiyama agree to 12 digits or more for the five-body system. The equivalence is already sufficiently confirmed at this stage. As a further check, we also compared the results of SVM calculations with the same random-number sequences. In double precision, the selected basis functions diverge along the way, but the energies obtained agreed within the spread among different random-number sequences (Table~\ref{tab:isglgvr}). In quadruple precision, the two calculations selected the same basis functions and gave the same energy (Table~\ref{tab:isglgvr_quad}). Since the basis functions and the matrix elements are the same, the eigenfunctions are also the same.

The ground-state energy of five $^4$He atoms was $-1.30874$~K in the CG+SGVR calculation with the Parallel SVM$^{+}$ and $-1.30846$~K in the conventional ISGL calculation. In the calculations in which the Parallel SVM$^{+}$ was applied to basis functions of the form of Eq.~\eqref{eq:isgl_basis}, the energies agreed at $-1.30869$~K whether the matrix elements were obtained with the ISGL or with the QGVR. The root-mean-square radius in the CG+SGVR calculation is $4.9178$~\AA.

With this unification, the techniques for choosing basis functions that have been developed separately for the CG and for the ISGL can be combined with either way of calculating the matrix elements. The ISGL calculation with the SVM is one example: compared with the conventional ISGL calculation, the number of basis functions was reduced to one twelfth and the memory required to store the matrices by two orders of magnitude. In addition, codes developed by different groups can be compared to high digits to find errors.

We will extend the present formulation to systems of six or more particles, to systems of fermions, and to spin-dependent forces. The reductions in the number of basis functions and in the memory, and the comparison between codes, mentioned above, are examples of the advantages for systems of six or more particles. When spin-dependent forces are included, many channels are mixed and the number of basis functions grows rapidly. A typical example is the tensor force in nuclei, which mixes states whose orbital angular momenta differ by 2. The SVM and the GVR are methods that suppress this growth. With the GVR, all states can be represented with up to the TGVR even when the number of particles is increased \cite{Suzuki2008,Aoyama2012}, and the TGVR has been used in calculations of four-nucleon systems with realistic nuclear forces including the tensor force \cite{Aoyama2012}. With the unification of this paper, they have become readily applicable on the ISGL side as well. As a first step, a CG+SGVR calculation of the system of six $^4$He atoms is in progress, and the results will be reported in a separate paper.

\begin{acknowledgments}
This work was supported by the Japan Society for the Promotion of Science (JSPS) KAKENHI with Grant Number JP25H01270 and by the ERATO TOMOE project with Grant Number JPMJER2304. We used the supercomputer Miyabi (the University of Tokyo and the University of Tsukuba), provided by the Multidisciplinary Cooperative Research Program in the Center for Computational Sciences, University of Tsukuba. Part of the development was carried out on the supercomputer Fugaku at the RIKEN Center for Computational Science (HPCI project ID: hp250328). We thank Y.~Suzuki for careful explanations of the CG+GVR at an early stage of this research. We thank E.~Hiyama, the author of the ISGL code, for careful explanations of the ISGL and for providing the code. The source code was developed with the assistance of Claude (Anthropic) and checked by GPT (OpenAI). Claude and GPT were also used to check the manuscript for errors in grammar, logical consistency, and the equations.
\end{acknowledgments}

\appendix
\section{Matrix elements of the basis functions written in partial waves for each Jacobi coordinate}
\label{sec:appendix}

We give the matrix elements of the basis functions of Eq.~\eqref{eq:isgl_basis}. The expressions are written for total angular momentum $J$ and its projection $M$; the calculations of this paper use $J=0$. The generating function, the overlap of the generating functions, and the form of the matrix elements are common to (i) and (ii) of Sec.~\ref{sec:genfun}. We first give this common part, and then, for (i) the projection by Gaussian lobes (ISGL, Appendix~\ref{app:isgl}) and (ii) the TEP (QGVR, Appendix~\ref{app:qgvr}), we give the definition of the projection and the angular coefficients. The method (ii) was given in Ref.~\cite{Varga1995}, and for four-body systems the expressions for the case in which three vectors carry angular momentum (TGVR) are available \cite{Aoyama2012}. What is given here are the expressions for the five-body system in which the four vectors are the four Jacobi coordinates themselves.

\subsection*{Generating function and basis functions}

Let $\bR^{(c)}_1,\dots,\bR^{(c)}_4$ be the Jacobi coordinates for a labeling $c$ of the atoms, and take the generating function on them as
\begin{equation}
\begin{gathered}
g^{(c)}(\bse_1,\dots,\bse_4)=\exp\Bigl[-\frac12\sum_{i=1}^{4}A_i\,\bigl(\bR^{(c)}_i\bigr)^2+\sum_{i=1}^{4}\bse_i\!\cdot\!\bR^{(c)}_i\Bigr],\\
A_i=\frac{2}{b_i^2}
\end{gathered}
\label{eqB:g}
\end{equation}
$b_i$ is the range parameter of the Gaussian function on the coordinate $\bR^{(c)}_i$ [Eq.~\eqref{eq:isgl_radial}]. Equation~\eqref{eqB:g} is Eq.~\eqref{eq:gen} with $\Omega_{jk}=\tfrac12A_j\delta_{jk}$. $g^{(c)}$ is a function in which the angular momenta are not specified; when it is expanded in $\bse_i$, the term of order $l$ in $\bse_i$ contains the product of a polynomial of degree $l$ in $\bR_i$ and a Gaussian function. The projection that extracts from this term the component with angular momentum $(l,m)$ is denoted by $\mathcal{P}_{lm}$ [Eq.~\eqref{eq:proj}]. The basis function of channel $a$ [Eq.~\eqref{eq:isgl_basis}] is obtained by applying the projection to each of the four coordinates and coupling the angular momenta:
\begin{align}
\Phi^{(c)}_a&=\prod_{i=1}^{4}N_{b_iL_i}\sum_{m_1,\dots,m_4}\mathcal{J}_a(m_1,\dots,m_4) \notag\\
&\quad\times\mathcal{P}_{L_1m_1}\mathcal{P}_{L_2m_2}\mathcal{P}_{L_3m_3}\mathcal{P}_{L_4m_4} \notag\\
&\quad\times\bigl[g^{(c)}(\bse_1,\bse_2,\bse_3,\bse_4)\bigr].
\label{eqA:basis}
\end{align}
$\mathcal{P}_{L_im_i}$ acts on $\bse_i$. The explicit forms of the projection are given in Appendices~\ref{app:isgl} and \ref{app:qgvr}. $N_{bl}$ is the normalization constant, and $\mathcal{J}_a$ is the coefficient that couples the four angular momenta to total angular momentum $J$ and projection $M$,
\begin{align}
N_{bl}&=\Bigl[\frac{2^{\,l+2}\,(2/b^2)^{l+3/2}}{\sqrt{\pi}\,(2l+1)!!}\Bigr]^{1/2}, \label{eqB:norm}\\
\mathcal{J}_a(m_1,\dots,m_4)&=(L_1m_1\,L_2m_2|L_{12}m_{12}) \notag\\
&\quad\times(L_{12}m_{12}\,L_3m_3|L_{123}m_{123}) \notag\\
&\quad\times(L_{123}m_{123}\,L_4m_4|JM)
\label{eqB:cg}
\end{align}
The matrix elements are taken between basis functions with the same $J$ and $M$. Since the Hamiltonian is invariant under rotations, they do not depend on $M$.

\subsection*{Overlap of the generating functions}

We write the overlap of two generating functions with labelings $c$ and $c'$ as
\begin{align}
G(\bse_1,\dots,\bse_8)&=\int d\bR_1\,d\bR_2\,d\bR_3\,d\bR_4 \notag\\
&\quad\times g^{(c)}(\bse_1,\dots,\bse_4)\;g^{(c')}(\bse_5,\dots,\bse_8)
\label{eqB:G}
\end{align}
The four coordinates of $g^{(c)}$ are numbered $p=1,\dots,4$ and those of $g^{(c')}$ $p=5,\dots,8$, with $A_p=2/b_p^2$ and the vectors written as $\bse_p$. The integration variables are the coordinates of $c'$, $\bR_j\equiv\bR^{(c')}_j$.

The coordinates of $c$ are expressed in terms of those of $c'$:
\begin{equation}
\bR^{(c)}_i=\sum_{j=1}^{4}u_{ij}\,\bR_j\qquad(i=1,\dots,4).
\label{eqB:trans}
\end{equation}
The coefficients $u_{ij}$ are determined by the definitions of the two sets of Jacobi coordinates. For example, if both are of the 4(K)+1 type, with the atoms arranged in the order $1,2,3,4,5$ in $c$ and $1,2,3,5,4$ in $c'$,
\begin{equation}
\begin{gathered}
\bR^{(c)}_1=\bR_1,\quad \bR^{(c)}_2=\bR_2,\\
\bR^{(c)}_3=\tfrac14\bR_3+\bR_4,\quad
\bR^{(c)}_4=\tfrac{15}{16}\bR_3-\tfrac14\bR_4
\end{gathered}
\label{eqB:transex}
\end{equation}
Substituting Eq.~\eqref{eqB:trans} into Eq.~\eqref{eqB:G}, the exponent becomes $-\frac12\sum_{j,k}B_{jk}\bR_j\!\cdot\!\bR_k+\sum_j\bm{z}_j\!\cdot\!\bR_j$, where
\begin{align}
B_{jk}&=\sum_{i=1}^{4}A_i\,u_{ij}u_{ik}+A_{4+j}\,\delta_{jk}, \label{eqB:B}\\
\bm{z}_j&=\sum_{p=1}^{8}\Gamma_{pj}\,\bse_p, \notag\\
\Gamma_{pj}&=u_{pj}\quad(p=1,\dots,4), \notag\\
\Gamma_{4+k,\,j}&=\delta_{jk}\quad(k=1,\dots,4) \label{eqB:Gamma}
\end{align}
The Gaussian integral gives
\begin{align}
G(\bse_1,\dots,\bse_8)&=\Bigl(\frac{(2\pi)^{4}}{\det B}\Bigr)^{3/2} \notag\\
&\quad\times\exp\Bigl[\,\sum_{p<q}\rho_{pq}\,\bse_p\!\cdot\!\bse_q+\frac12\sum_{p=1}^{8}\rho_{pp}\,\bse_p^{\,2}\Bigr],
\label{eqB:Gres}
\end{align}
\begin{equation}
\rho_{pq}=\sum_{j,k=1}^{4}\Gamma_{pj}\,(B^{-1})_{jk}\,\Gamma_{qk}
\label{eqB:rho}
\end{equation}
$G$ is determined solely by the two sets of Jacobi coordinates ($u_{ij}$) and the eight range parameters of the Gaussian functions, and does not contain the angular momenta of the channels. $\rho_{pq}$ in Eqs.~\eqref{eq:Ggen} and \eqref{eq:ovgen} is this $\rho_{pq}$, and $D$ is related by $\det B=16D$.

\subsection*{Overlap matrix elements}

Since the projection acts on $\bse_p$ and the integration is over the coordinates, their order can be interchanged. The overlap of the basis functions of channel $a$ (labeling $c$) and channel $b$ (labeling $c'$) is therefore obtained by applying eight projections to the overlap $G$ of the generating functions. The complex conjugate is taken for the basis function on the left. We write the orbital angular momenta of the eight coordinates as $l_p$ ($l_1,\dots,l_4$ are $L_1,\dots,L_4$ of $a$, and $l_5,\dots,l_8$ are $L_1,\dots,L_4$ of $b$).

We expand the exponential of Eq.~\eqref{eqB:Gres}. What remains after the projection are the terms that are of exactly order $l_p$ in each of the eight $\bse_p$ and do not contain $\bse_p^{\,2}$ (Appendices~\ref{app:isgl} and \ref{app:qgvr}). If the term $\bse_p\!\cdot\!\bse_q$ is taken to the power $n_{pq}$, the order in $\bse_p$ is $\sum_{q(\neq p)}n_{pq}$, so that
\begin{align}
\bigl\langle\Phi^{(c)}_a\big|\Phi^{(c')}_b\bigr\rangle
&=\Bigl(\prod_{p=1}^{8}N_{b_pl_p}\Bigr)\Bigl(\frac{(2\pi)^{4}}{\det B}\Bigr)^{3/2}\,Z(\rho), \label{eqB:overlap}\\
Z(\rho)&=\sum_{\{n\}}\mathcal{C}_{\{n\}}\prod_{p<q}\frac{\rho_{pq}^{\,n_{pq}}}{n_{pq}!} \label{eqB:Z}
\end{align}
The sum runs over all sets of non-negative integers $n_{pq}$ ($1\le p<q\le8$) that satisfy
\begin{equation}
\sum_{q\,(\neq p)}n_{pq}=l_p\qquad(p=1,\dots,8;\quad n_{qp}\equiv n_{pq})
\label{eqB:ncond}
\end{equation}
$Z(\rho)$ is a polynomial in the 28 quantities $\rho_{pq}$. Equation~\eqref{eqB:overlap} is Eq.~\eqref{eq:ovgen} of the main text. $\mathcal{C}_{\{n\}}$ is the coefficient that collects the sums or integrals over the angles of the remaining terms. It has the same value for the two projections; only the way it is evaluated differs [Eq.~\eqref{eq:AO}]. The two ways are given in Appendices~\ref{app:isgl} and \ref{app:qgvr}.

In Eq.~\eqref{eqB:overlap}, $\det B$ and $\rho_{pq}$, which come from the generating function, depend on the range parameters of the Gaussian functions and on the labelings, whereas $\mathcal{C}_{\{n\}}$ is determined solely by the angular momenta of the two channels. $\mathcal{C}_{\{n\}}$ therefore needs to be calculated only once for each pair of channels. When all angular momenta are 0, all $n_{pq}$ are 0 and $\rho_{pq}$ does not appear. When $a$ and $b$ have the same type of Jacobi coordinates and $c=c'$, $u_{ij}=\delta_{ij}$ and, among the $\rho_{pq}$ with $p<q$, only $\rho_{j,4+j}=1/(A_j+A_{4+j})$ between the same coordinates are nonzero; if the set of angular momenta $(L_1,L_2,L_{12},L_3,L_{123},L_4)$ is also the same for $a$ and $b$, Eq.~\eqref{eqB:overlap} becomes
\begin{equation}
\bigl\langle\Phi^{(c)}_a\big|\Phi^{(c)}_b\bigr\rangle
=\prod_{j=1}^{4}\Bigl(\frac{2\sqrt{A_jA_{4+j}}}{A_j+A_{4+j}}\Bigr)^{L_j+3/2}
\label{eqB:same}
\end{equation}

\subsection*{Matrix elements of the kinetic energy}

The kinetic energy with the center-of-mass motion removed is written in the coordinates of the basis function on the right, $\bR_j\equiv\bR^{(c')}_j$:
\begin{equation}
T=-\sum_{j=1}^{4}\frac{\hbar^2}{2\mu_j}\nabla_{\bR_j}^2.
\label{eqB:T}
\end{equation}
$\mu_j$ is the reduced mass for the coordinate $\bR_j$: $(\mu_1,\mu_2,\mu_3,\mu_4)=(\tfrac12,\tfrac23,\tfrac34,\tfrac45)\,m$ for the 4(K)+1 type, $(\tfrac12,\tfrac23,\tfrac65,\tfrac12)\,m$ for the 3+2 type, and $(\tfrac12,\tfrac12,1,\tfrac45)\,m$ for the 4(H)+1 type. Sandwiching $T$ between the two generating functions gives
\begin{align}
&\int d\bR_1\cdots d\bR_4\;g^{(c)}\,T\,g^{(c')} \notag\\
&\quad=\frac{\hbar^2}{2}\Bigl[R-\sum_{p<q}Q_{pq}\,\bse_p\!\cdot\!\bse_q-\frac12\sum_{p=1}^{8}Q_{pp}\,\bse_p^{\,2}\Bigr] \notag\\
&\qquad\times G(\bse_1,\dots,\bse_8)
\label{eqB:GT}
\end{align}
with the coefficients
\begin{align}
R&=3\sum_{j=1}^{4}\frac{A_{4+j}}{\mu_j}\Bigl[1-A_{4+j}\,(B^{-1})_{jj}\Bigr], \label{eqB:R}\\
Q_{pq}&=2\sum_{j=1}^{4}\frac{c_{jp}\,c_{jq}}{\mu_j}, \notag\\
c_{jp}&=\delta_{p,\,4+j}-A_{4+j}\sum_{k=1}^{4}(B^{-1})_{jk}\,\Gamma_{pk} \label{eqB:Q}
\end{align}
We apply the projections to Eq.~\eqref{eqB:GT}. The terms in $\bse_p^{\,2}$ vanish. Since multiplying by the term $\bse_p\!\cdot\!\bse_q$ is equivalent to differentiating $Z$ of Eq.~\eqref{eqB:Z} with respect to $\rho_{pq}$, we obtain
\begin{align}
\bigl\langle\Phi^{(c)}_a\big|T\big|\Phi^{(c')}_b\bigr\rangle
&=\frac{\hbar^2}{2}\Bigl(\prod_{p=1}^{8}N_{b_pl_p}\Bigr)\Bigl(\frac{(2\pi)^{4}}{\det B}\Bigr)^{3/2} \notag\\
&\quad\times\Bigl[R-\sum_{p<q}Q_{pq}\frac{\partial}{\partial\rho_{pq}}\Bigr]Z(\rho)
\label{eqB:kin}
\end{align}
The differentiation is applied to the polynomial $Z(\rho)$, regarding the 28 quantities $\rho_{pq}$ as independent variables.

\subsection*{Matrix elements of the potential}

The two-body force is the sum of Gaussian functions of Eq.~\eqref{eq:V}, $V(r)=\sum_tV_t\,e^{-\lambda_tr^2}$. The relative coordinate of atoms $i$ and $j$ is expressed in the coordinates of the basis function on the right:
\begin{equation}
\br_j-\br_i=\sum_{k=1}^{4}d_k\,\bR_k.
\label{eqB:w}
\end{equation}
The coefficients $d_k$ are determined by the pair $(i,j)$ of atoms and the labeling $c'$. For example, for the 4(K)+1 type with the atoms arranged in the order $1,2,3,4,5$, $\br_2-\br_1=\bR_1$ and $\br_5-\br_4=\bR_4-\tfrac34\bR_3$. Sandwiching $e^{-\lambda_t|\br_j-\br_i|^2}$ between the two generating functions adds $-\lambda_t\sum_{k,k'}d_kd_{k'}\,\bR_k\!\cdot\!\bR_{k'}$ to the exponent of Eq.~\eqref{eqB:G}. Therefore, replacing the matrix $B$ of Eq.~\eqref{eqB:B} by
\begin{equation}
\tilde{B}_{kk'}=B_{kk'}+2\lambda_t\,d_kd_{k'}
\label{eqB:Btilde}
\end{equation}
and writing the coefficients obtained from $\tilde{B}$ through Eq.~\eqref{eqB:rho} as $\tilde{\rho}_{pq}$, we obtain
\begin{equation}
\bigl\langle\Phi^{(c)}_a\big|e^{-\lambda_t|\br_j-\br_i|^2}\big|\Phi^{(c')}_b\bigr\rangle
=\Bigl(\prod_{p=1}^{8}N_{b_pl_p}\Bigr)\Bigl(\frac{(2\pi)^{4}}{\det\tilde{B}}\Bigr)^{3/2}\,Z(\tilde{\rho})
\label{eqB:pot}
\end{equation}
where $Z$ is the same as in the overlap, Eq.~\eqref{eqB:Z}.

\subsection*{Symmetrization}

The basis function that is symmetric under permutations of the five atoms is the sum over the labelings $c$, $\sum_c\Phi^{(c)}_a$. This is a constant multiple of $\mathcal{S}\Phi_a$ of the main text, and multiplying a basis function by a constant does not change the eigenvalues of Eq.~\eqref{eq:gev}. Of the $5!=120$ permutations, the exchange of the two atoms connected by a single coordinate (atoms 1 and 2 for $\bR_1$ of the 4(K)+1 type) only reverses the sign of that coordinate and multiplies $\Phi_a$ by $(-1)^{l}$, where $l$ is the angular momentum of that coordinate. For odd $l$, the two terms cancel and the symmetrized function vanishes, so that $l$ is restricted to even values (Sec.~\ref{sec:hamiltonian}). For even $l$, the two terms are the same function, and only one of them is kept in the sum. The number $\kappa_a$ of labelings is therefore not 120 but $120/2=60$ for the 4(K)+1 type, which has one such coordinate ($\bR_1$), and $120/4=30$ for the 3+2 type ($\bR_1$ and $\bR_4$) and the 4(H)+1 type ($\bR_1$ and $\bR_2$), which have two. The overlap matrix elements and the Hamiltonian matrix elements between the symmetrized basis functions [Eq.~\eqref{eq:gev}] are
\begin{align}
\mathcal{N}_{ab}&=\kappa_a\sum_{c'}\bigl\langle\Phi^{(1)}_a\big|\Phi^{(c')}_b\bigr\rangle, \label{eqB:Nab}\\
\mathcal{H}_{ab}&=\kappa_a\sum_{c'}\Bigl[\bigl\langle\Phi^{(1)}_a\big|T\big|\Phi^{(c')}_b\bigr\rangle \notag\\
&\quad+\sum_{i<j}\sum_{t}V_t\,\bigl\langle\Phi^{(1)}_a\big|e^{-\lambda_t|\br_j-\br_i|^2}\big|\Phi^{(c')}_b\bigr\rangle\Bigr] \label{eqB:Hab}
\end{align}
where $c=1$ is the labeling with the atoms arranged in the order $1,2,3,4,5$, the sum over $c'$ runs over all labelings of the type of $b$, and the sum over $i<j$ runs over the 10 pairs of atoms. Equations~\eqref{eqB:overlap}, \eqref{eqB:kin}, and \eqref{eqB:pot} are used for each term of the sums.

\subsection*{Projections in the ISGL and in the QGVR}

The expressions up to this point are common to (i) and (ii), and the only difference is how the projection $\mathcal{P}_{lm}$ is performed. Written side by side, the two projections acting on a function $f(\bse)$ of the vector $\bse$ are
\begin{align}
\mathcal{P}_{lm}\bigl[f\bigr]&=\lim_{\xi\to0}\Bigl(\frac{2}{\xi}\Bigr)^{l}
\sum_{\sigma=1}^{n_{lm}}w^{lm}_{\sigma}\,f(\xi\bm{e}^{lm}_{\sigma})&&\text{(ISGL)}, \label{eqA:P}\\
\mathcal{P}_{lm}\bigl[f\bigr]&=\frac{B_{l}}{l!}\int d\bee\;Y_{lm}(\bee)\,\frac{\partial^{\,l}}{\partial s^{\,l}}\,f(s\,\bee)\Big|_{s=0}&&\text{(QGVR)} \label{eqB:basis}
\end{align}
In the ISGL, each of a finite number of vectors $\bm{e}^{lm}_{\sigma}$ is multiplied by a weight $w^{lm}_{\sigma}$ and summed, and the term of order $l$ in $\bse$ is extracted in the limit $\xi\to0$. In the QGVR, with $\bse=s\,\bee$, the unit vector $\bee$ in all directions is multiplied by $Y_{lm}(\bee)$ and integrated, and the term of order $l$ is extracted by differentiating $l$ times with respect to $s$. Here $B_l=(2l+1)!!/(4\pi)$. Both give the same function of Eq.~\eqref{eq:proj} from the generating function of a single coordinate. The angular coefficients $\mathcal{C}_{\{n\}}$ therefore also have the same values for the two projections; only the way they are evaluated differs. In what follows, we describe the two ways of evaluating them.

\subsection{Projection by Gaussian lobes (ISGL)}
\label{app:isgl}

Equation~\eqref{eqA:P} is the projection by Gaussian lobes whose centers are shifted infinitesimally \cite{Hiyama2003,Hiyama2012}. Since $e^{-\frac12AR^2+\bse\cdot\bR}$ is proportional to a Gaussian function whose center is shifted by $\bse/A$ (Sec.~\ref{sec:genfun}), the limit $\xi\to0$ corresponds to shifting the center of the Gaussian function infinitesimally. $w^{lm}_{\sigma}$ are real weights and $\bm{e}^{lm}_{\sigma}$ are dimensionless vectors (complex vectors in general); they are chosen such that, when $f$ is expanded in $\bse$, the terms of order lower than $l$ and the terms containing $\bse^{\,2}$ vanish in the sum over $\sigma$ and only the component with angular momentum $(l,m)$ remains from the term of order $l$. The terms of order higher than $l$ vanish for $\xi\to0$. The set satisfying these conditions is not unique, but the matrix elements do not depend on the choice of the set. Among the possible sets, we follow the definition in the ISGL code written by Hiyama. The sets for $l\le2$ are listed in Table~\ref{tabA:lobe}. Each row of the table gives, for one $(l,m)$, the vectors $\bm{e}^{lm}_{\sigma}$ and their weights $w^{lm}_{\sigma}$. $\hat{\bm{x}}$, $\hat{\bm{y}}$, and $\hat{\bm{z}}$ are the unit vectors along the coordinate axes, and $\bm{0}$ is the zero vector. A row with $\pm$ represents two points, with the signs taken in the same order. The row $(2,1)$ represents the four points with $\zeta=\pm1$ and $\zeta'=\pm1$. For $m<0$, we take $w^{l,-m}_{\sigma}=(-1)^m w^{lm}_{\sigma}$ and $\bm{e}^{l,-m}_{\sigma}=(\bm{e}^{lm}_{\sigma})^{*}$.

\begin{table}[t]
\centering
\caption{Vectors $\bm{e}^{lm}_{\sigma}$ and weights $w^{lm}_{\sigma}$ of the Gaussian lobes used in the calculations of this paper ($l\le2$, $m\ge0$).}
\label{tabA:lobe}
\renewcommand{\arraystretch}{1.7}
\begin{tabular}{cll}
\toprule
$(l,m)$ & $\bm{e}^{lm}_{\sigma}$ & $w^{lm}_{\sigma}$ \\
\midrule
$(0,0)$ & $\bm{0}$ & $\sqrt{\dfrac{1}{4\pi}}$ \\
$(1,0)$ & $\pm\hat{\bm{z}}$ & $\pm\dfrac14\sqrt{\dfrac{3}{4\pi}}$ \\
$(1,1)$ & $\pm(\hat{\bm{x}}+i\hat{\bm{y}})$ & $\mp\dfrac14\sqrt{\dfrac{3}{8\pi}}$ \\
$(2,0)$ & $\pm\hat{\bm{z}}$ & $\dfrac12\sqrt{\dfrac{5}{16\pi}}$ \\
 & $\pm\hat{\bm{x}}$ & $-\dfrac14\sqrt{\dfrac{5}{16\pi}}$ \\
 & $\pm i\hat{\bm{y}}$ & $\dfrac14\sqrt{\dfrac{5}{16\pi}}$ \\
 & $\bm{0}$ & $-\sqrt{\dfrac{5}{16\pi}}$ \\
$(2,1)$ & $\tfrac12\bigl[\zeta(\hat{\bm{x}}+i\hat{\bm{y}})+\zeta'\hat{\bm{z}}\bigr]$ & $-\zeta\zeta'\,\dfrac14\sqrt{\dfrac{15}{8\pi}}$ \\
$(2,2)$ & $\pm(\hat{\bm{x}}+i\hat{\bm{y}})$ & $\dfrac14\sqrt{\dfrac{15}{32\pi}}$ \\
 & $\bm{0}$ & $-\dfrac12\sqrt{\dfrac{15}{32\pi}}$ \\
\bottomrule
\end{tabular}
\end{table}

Applied to the generating function of a single coordinate, it gives
\begin{equation}
\mathcal{P}_{lm}\bigl[e^{-\frac12AR^2+\bse\cdot\bR}\bigr]=R^{\,l}e^{-\frac12AR^2}Y_{lm}(\hat{\bR})
\label{eqA:isgl}
\end{equation}
which is the function of Eq.~\eqref{eq:proj}.

The differentiation with respect to $\rho_{pq}$ in the kinetic-energy expression, Eq.~\eqref{eqB:kin}, can also be evaluated in the following form. This rewriting does not depend on the method of projection. We write the bracket of Eq.~\eqref{eqB:GT} as $R\,(1+y)$, with
\begin{equation}
y=-\frac{1}{R}\Bigl[\sum_{p<q}Q_{pq}\,\bse_p\!\cdot\!\bse_q+\frac12\sum_{p=1}^{8}Q_{pp}\,\bse_p^{\,2}\Bigr].
\label{eqA:y}
\end{equation}
and express $1+y$ as a superposition of exponentials, which is absorbed into the exponent of $G$:
\begin{equation}
\begin{gathered}
1+y=\sum_{h=0}^{K}g_h\,e^{x_hy}+O(y^{K+1}),\\
\sum_{h=0}^{K}g_h\,\frac{x_h^{\,k}}{k!}=\delta_{k0}+\delta_{k1}\quad(k=0,\dots,K).
\end{gathered}
\label{eqA:kata}
\end{equation}
The second expression of Eq.~\eqref{eqA:kata} is the set of simultaneous linear equations that determines the $K+1$ coefficients $g_h$ from the condition that, when the exponentials on the right-hand side are expanded in $y$, the coefficient of each order up to $K$ agrees with that of $1+y$ on the left-hand side. If the $x_h$ are mutually different, the $g_h$ are determined uniquely, and analytically the matrix elements do not depend on the choice of $x_h$. In numerical calculations, $x_h$ must be chosen such that these linear equations can be solved stably. The ISGL code written by Hiyama uses $x_h=0.08\times1.6^{h}$ ($h=0,\dots,K$), and the same values are used in the calculations of this paper. For the five pairs of Table~\ref{tab:num}, the kinetic-energy matrix elements obtained with these $x_h$ agree to 13 digits or more with the values obtained from the derivative of Eq.~\eqref{eqB:kin}. Since the terms that remain after the projection contain exactly
\begin{equation}
K=\frac12\sum_{p=1}^{8}l_p
\label{eqA:K}
\end{equation}
factors of the form $\bse_p\!\cdot\!\bse_q$, the terms of order $K+1$ or higher in $y$ do not contribute, and the replacement of Eq.~\eqref{eqA:kata} does not change the matrix elements. After the replacement, Eq.~\eqref{eqB:GT} is a superposition of $G$ with $\rho_{pq}$ replaced by $\rho_{pq}-x_hQ_{pq}/R$, so that
\begin{equation}
\begin{gathered}
\Bigl[R-\sum_{p<q}Q_{pq}\frac{\partial}{\partial\rho_{pq}}\Bigr]Z(\rho)
=R\sum_{h=0}^{K}g_h\,Z\bigl(\rho^{(h)}\bigr),\\
\rho^{(h)}_{pq}=\rho_{pq}-\frac{x_h}{R}\,Q_{pq}
\end{gathered}
\label{eqA:kin}
\end{equation}

We apply this projection to $G$ of Eq.~\eqref{eqB:Gres}. For the basis function on the left ($p\le4$), $\bm{e}^{lm}_{\sigma}$ is replaced by its complex conjugate $\bm{e}^{lm*}_{\sigma}$. Here $\bse_p\!\cdot\!\bse_q=s_{px}s_{qx}+s_{py}s_{qy}+s_{pz}s_{qz}$, and no complex conjugate is taken even for complex vectors. What remains is a weighted sum over a finite number of directions,
\begin{equation}
\mathcal{A}_{\{n\}}=\sum_{m_1,\dots,m_8}\mathcal{J}_a\,\mathcal{J}_b
\sum_{\sigma_1,\dots,\sigma_8}\;\prod_{p=1}^{8}w^{l_pm_p}_{\sigma_p}
\prod_{p<q}\bigl(\tilde{\bm{e}}_p\!\cdot\!\tilde{\bm{e}}_q\bigr)^{n_{pq}}
\label{eqA:D}
\end{equation}
where $\tilde{\bm{e}}_p$ is $\bm{e}^{l_pm_p*}_{\sigma_p}$ for $p\le4$ and $\bm{e}^{l_pm_p}_{\sigma_p}$ for $p\ge5$. The angular coefficient of Eq.~\eqref{eqB:Z} is therefore
\begin{equation}
\mathcal{C}_{\{n\}}=2^{\sum_pl_p}\,\mathcal{A}_{\{n\}}.
\label{eqA:CA}
\end{equation}

Equation~\eqref{eqA:CA} can be rewritten into the QGVR expression, Eq.~\eqref{eqB:CO}, as follows. By Eq.~\eqref{eqB:ncond}, the factor $\prod_{p<q}(\tilde{\bm{e}}_p\!\cdot\!\tilde{\bm{e}}_q)^{n_{pq}}$ in the sum of Eq.~\eqref{eqA:D} is a homogeneous polynomial of degree $l_p$ in each of the eight $\tilde{\bm{e}}_p$. For a homogeneous polynomial of degree $l$, the relation of Eq.~\eqref{eqA:lemma}, which replaces the weighted sum over the Gaussian lobes by an integral over the direction of a unit vector, holds (it is shown in Appendix~\ref{app:qgvr}). Applying it from the right-hand side to the left-hand side successively for $p=1,\dots,8$ (its complex conjugate for $p\le4$) gives
\begin{align}
2^{\sum_pl_p}\,\mathcal{A}_{\{n\}}
&=\Bigl(\prod_{p=1}^{8}B_{l_p}\Bigr)\sum_{m_1,\dots,m_8}\mathcal{J}_a\,\mathcal{J}_b \notag\\
&\quad\times\int\prod_{p=1}^{8}d\bee_p\;\prod_{p=1}^{4}Y^{*}_{l_pm_p}(\bee_p)\prod_{p=5}^{8}Y_{l_pm_p}(\bee_p) \notag\\
&\quad\times\prod_{p<q}\bigl(\bee_p\!\cdot\!\bee_q\bigr)^{n_{pq}} \notag\\
&=\Bigl(\prod_{p=1}^{8}B_{l_p}\Bigr)\mathcal{O}_{\{n\}}.
\label{eqA:toQ}
\end{align}
The last equality is the definition of $\mathcal{O}_{\{n\}}$ [Eq.~\eqref{eqB:Odef}], and the right-hand side is Eq.~\eqref{eqB:CO}.

\subsection{Taylor expansion projection (TEP) of the QGVR}
\label{app:qgvr}

Writing a vector $\bse$ in terms of its magnitude $s$ and a unit vector $\bee$ as $\bse=s\,\bee$, we have \cite{Varga1995}
\begin{equation}
\begin{gathered}
R^{\,l}\,Y_{lm}(\hat{\bR})=\frac{B_l}{l!}\int d\bee\;Y_{lm}(\bee)\;
\frac{\partial^{\,l}}{\partial s^{\,l}}\,e^{s\,\bee\cdot\bR}\Big|_{s=0},\\
B_l=\frac{(2l+1)!!}{4\pi}
\end{gathered}
\label{eqB:id}
\end{equation}
where $\int d\bee$ is the integral over the direction of the unit vector. Differentiating $l$ times with respect to $s$ and setting $s=0$ leaves $(\bee\!\cdot\!\bR)^l$, and multiplying by $Y_{lm}(\bee)$ and integrating over the direction leaves its component with angular momentum $l$. The projection of Eq.~\eqref{eqB:basis} therefore gives the function of Eq.~\eqref{eq:proj}.

We apply this projection to $G$ of Eq.~\eqref{eqB:Gres} for the eight $\bse_p=s_p\bee_p$. Since the complex conjugate is taken for the basis function on the left, $Y_{l_pm_p}$ is replaced by $Y^{*}_{l_pm_p}$ for $p\le4$. We expand the exponential of Eq.~\eqref{eqB:Gres}. If the term $s_ps_q\,\bee_p\!\cdot\!\bee_q$ is taken to the power $n_{pq}$ and the term $s_p^{\,2}$ to the power $k_p$, the order in $s_p$ is $\sum_{q(\neq p)}n_{pq}+2k_p$. The differentiation retains only the terms for which this equals $l_p$ and gives $l_p!$. Since such a term is of order $l_p-2k_p$ in $\bee_p$, those with $k_p>0$ vanish in the integral over the direction with $Y_{l_pm_p}(\bee_p)$. What remains is therefore an integral over the directions of the eight unit vectors,
\begin{align}
\mathcal{O}_{\{n\}}&=\sum_{m_1,\dots,m_8}\mathcal{J}_a\,\mathcal{J}_b
\int\prod_{p=1}^{8}d\bee_p \notag\\
&\quad\times\prod_{p=1}^{4}Y^{*}_{l_pm_p}(\bee_p)\prod_{p=5}^{8}Y_{l_pm_p}(\bee_p) \notag\\
&\quad\times\prod_{p<q}\bigl(\bee_p\!\cdot\!\bee_q\bigr)^{n_{pq}},
\label{eqB:Odef}
\end{align}

$\mathcal{O}_{\{n\}}$ is obtained as follows. From Eq.~\eqref{eqB:ncond}, the total order in $\bee_p$ is exactly $l_p$, so that only the component of highest order of $(\bee_p\!\cdot\!\bee_q)^{n}$,
\begin{equation}
\bigl(\bee_p\!\cdot\!\bee_q\bigr)^{n}\;\longrightarrow\;\frac{n!}{B_n}\sum_{\mu=-n}^{n}Y_{n\mu}(\bee_p)\,Y^{*}_{n\mu}(\bee_q)
\label{eqB:top}
\end{equation}
contributes to the integral. For the same reason, the integral over one unit vector is given by coupling the angular momenta successively to their maximum values. With $\nu_i=n_1+\dots+n_i$ and $\kappa_i=\mu_1+\dots+\mu_i$,
\begin{align}
&\int d\bee\;Y^{*}_{\nu_k\kappa_k}(\bee)\prod_{i=1}^{k}Y_{n_i\mu_i}(\bee) \notag\\
&\quad=\prod_{i=2}^{k}C(\nu_{i-1},n_i)\,\bigl(\nu_{i-1}\,\kappa_{i-1}\;n_i\,\mu_i\big|\nu_i\,\kappa_i\bigr) \notag\\
&\quad\equiv S(n_1\mu_1,\dots,n_k\mu_k), \label{eqB:S}\\
&C(a,b)=\Bigl[\frac{(2a+1)(2b+1)}{4\pi\,(2a+2b+1)}\Bigr]^{1/2}(a\,0\;b\,0|a{+}b\;0) \label{eqB:C}
\end{align}
where $S=1$ for $k=1$. For a coordinate with $l_p=0$, no spherical harmonic is attached, and the integral is $\int d\bee\,Y_{00}=\sqrt{4\pi}$.

To each pair $(p,q)$ with $n_{pq}>0$ we assign $\mu_{pq}$ of Eq.~\eqref{eqB:top} ($-n_{pq}\le\mu_{pq}\le n_{pq}$). Using $Y^{*}_{n\mu}=(-1)^{\mu}Y_{n,-\mu}$, the unit vector $\bee_p$ is accompanied by $Y_{n_{pq}\,\mu_{pq}}$ from the pairs with $q>p$ and by $Y_{n_{qp},\,-\mu_{qp}}$ from the pairs with $q<p$. Writing the sum of these magnetic quantum numbers as $\tau_p$ and the value of Eq.~\eqref{eqB:S} for this sequence as $S_p$ ($S_p=\sqrt{4\pi}$ for $l_p=0$), we obtain
\begin{align}
\mathcal{O}_{\{n\}}&=\prod_{\substack{p<q\\ n_{pq}>0}}\frac{n_{pq}!}{B_{n_{pq}}}\;
\sum_{\{\mu\}}(-1)^{M+\sum_{p<q}\mu_{pq}} \notag\\
&\quad\times\mathcal{J}_a(\tau_1,\tau_2,\tau_3,\tau_4)\;\mathcal{J}_b(-\tau_5,-\tau_6,-\tau_7,-\tau_8) \notag\\
&\quad\times\prod_{p=1}^{8}S_p
\label{eqB:O}
\end{align}
The product is over the pairs with $n_{pq}>0$, and the sum is over the sets of $\mu_{pq}$ for those pairs. The integrals on the right ($p\ge5$) give a phase $(-1)^{\tau_p}$ through $Y_{l_pm_p}=(-1)^{m_p}Y^{*}_{l_p,-m_p}$, and since $\mathcal{J}_b$ is nonzero only for $\tau_5+\tau_6+\tau_7+\tau_8=-M$, their product is $(-1)^{M}$. Equation~\eqref{eqB:O} is a finite sum of Clebsch--Gordan coefficients. For four-body systems, an expression of this sum in terms of angular-momentum recoupling coefficients has been given \cite{Aoyama2012}.

The angular coefficient of Eq.~\eqref{eqB:Z} is therefore
\begin{equation}
\mathcal{C}_{\{n\}}=\Bigl(\prod_{p=1}^{8}B_{l_p}\Bigr)\mathcal{O}_{\{n\}}.
\label{eqB:CO}
\end{equation}

Equation~\eqref{eqB:CO} can be rewritten into Eq.~\eqref{eqA:CA} as follows. For any homogeneous polynomial $P(\bee)$ of degree $l$ in $\bee$,
\begin{equation}
B_l\int d\bee\;Y_{lm}(\bee)\,P(\bee)=2^{\,l}\sum_{\sigma=1}^{n_{lm}}w^{lm}_{\sigma}\,P(\bm{e}^{lm}_{\sigma})
\label{eqA:lemma}
\end{equation}
holds. For $P(\bee)=(\bee\!\cdot\!\bR)^{l}$, the left-hand side, by Eq.~\eqref{eqB:id}, and the right-hand side, by the term of order $l$ in $\bse$ of Eq.~\eqref{eqA:isgl}, are both equal to $l!\,R^{\,l}\,Y_{lm}(\hat{\bR})$, and every homogeneous polynomial of degree $l$ can be expressed as a superposition of polynomials of the form $(\bee\!\cdot\!\bR)^{l}$. Taking the complex conjugate of Eq.~\eqref{eqA:lemma} gives the same relation for $Y^{*}_{lm}$ and $\bm{e}^{lm*}_{\sigma}$. By Eq.~\eqref{eqB:ncond}, the integrand $\prod_{p<q}(\bee_p\!\cdot\!\bee_q)^{n_{pq}}$ of Eq.~\eqref{eqB:Odef} is a homogeneous polynomial of degree $l_p$ in each of the eight $\bee_p$. Applying Eq.~\eqref{eqA:lemma} successively for $p=1,\dots,8$ therefore gives
\begin{align}
\Bigl(\prod_{p=1}^{8}B_{l_p}\Bigr)\mathcal{O}_{\{n\}}
&=\sum_{m_1,\dots,m_8}\mathcal{J}_a\,\mathcal{J}_b\;
\prod_{p=1}^{8}\Bigl[2^{\,l_p}\sum_{\sigma_p}w^{l_pm_p}_{\sigma_p}\Bigr] \notag\\
&\quad\times\prod_{p<q}\bigl(\tilde{\bm{e}}_p\!\cdot\!\tilde{\bm{e}}_q\bigr)^{n_{pq}} \notag\\
&=2^{\sum_pl_p}\,\mathcal{A}_{\{n\}}
\label{eqA:equal}
\end{align}
The right-hand side is Eq.~\eqref{eqA:CA}, so that the angular coefficients $\mathcal{C}_{\{n\}}$ of the two projections coincide [Eq.~\eqref{eq:AO}]. The rewriting in the opposite direction is Eq.~\eqref{eqA:toQ} of Appendix~\ref{app:isgl}.

\end{document}